\documentclass[aps,prb,reprint,twocolumn,superscriptaddress,nofootinbib]{revtex4-2}

\usepackage{amsmath,amssymb}
\usepackage{graphicx}
\usepackage{bm}
\usepackage{hyperref}
\usepackage{physics}
\usepackage{xcolor}
\usepackage{enumitem}
\usepackage[T1]{fontenc}

\usepackage[most]{tcolorbox}   

\newtcbtheorem{theorem}{Theorem}{
  colback=gray!8,
  colframe=gray!60,
  fonttitle=\bfseries,
  coltitle=black,
  colbacktitle=gray!25,
  boxrule=0.5pt,
  arc=2pt,
  enhanced, breakable
}{thm}

\begin{document}

\title{Hubbard Models with Higher Symmetries: \\ Tractable Mott Transitions to Kitaev Spin Liquids}

\author{Ya-Cheng Chang}
\affiliation{Department of Electrical Engineering, National Taiwan University}
\author{Ruben Verresen}
\affiliation{Pritzker School of Molecular Engineering, University of Chicago, Chicago, IL 60637, USA}
\author{Ramanjit Sohal}
\affiliation{Pritzker School of Molecular Engineering, University of Chicago, Chicago, IL 60637, USA}

\date{\today}

\begin{abstract}
While the study of generalized symmetries has shed new light on phases of matter, a systematic understanding of their relevance to fermionic models with realistic two-body interactions has remained unclear. In this work, we bridge this gap with a framework for constructing Fermi-Hubbard models which realize any spin Hamiltonian in its Mott limit, whilst preserving the symmetries of the spin model at \emph{all} values of the Hubbard repulsion. These symmetries can aid in the solution of the Hubbard model, and their anomalies can place powerful constraints on the phase diagram. For Ising-type models, which support local symmetries, our framework demonstrates that several known solvable parent Hubbard models are unitarily equivalent.  For $d$-dimensional Kitaev-type models, we embed them into Hubbard models for which, unlike previously studied Kitaev-Hubbard models, the flux conservation and thus $\mathbb{Z}_2$ $(d-1)$-form symmetry is exact, which we show necessitates the inclusion of pairing terms. This symmetry renders the Hubbard model tractable in certain parameter regimes, where we show for any Hubbard strength it reduces to free fermions and the unfrustrated transverse-field Ising model. While the one-form symmetry is non-anomalous in the UV, it exhibits an emergent anomaly in the Mott phase. This identifies the gapless phase of the Kitaev honeycomb model as an intrinsically gapless topological phase, with symmetry-protected gapless physical fermionic boundary excitations despite those being gapped in the bulk of the Mott insulator. Our work thus provides a framework to study Hubbard models with designer symmetries by only controlling the hopping and pairing terms.
\end{abstract}

\maketitle

\tableofcontents

\section{Introduction}

Symmetries and solvable models are two powerful tools for studying quantum many-body systems~\cite{wen2004-qft-many-body,sachdev2023-quantum-phases}. Symmetry is a central organizing principle in classifying phases of matter. In the Landau paradigm~\cite{landau1937-phase-transitions}, phases of matter are classified by which symmetries are spontaneously broken and diagnosed through a local order parameter. In the case of symmetry-protected topological (SPT) order~\cite{gu2009-spt,pollmann2010-entanglement-spectrum,chen2012-spt-bosonic-systems,chen2013-spt-group-cohomology,senthil2015-spt-review}, the symmetry is not broken, but phases can still be distinguished by how the symmetry acts on, e.g., the anomalous boundaries. Conversely, solvable models shed light on how certain phases of matter can appear from microscopic interactions, and many illuminating solvable models owe their solvability to symmetry \cite{baxter1982-exactly-solved}.

The landscape of phenomena with a description in terms of symmetry has expanded in recent years due to the introduction of \emph{generalized symmetries} such as \emph{higher symmetries} \cite{gaiotto2015-generalized-symmetries,mcgreevy2023-generalized-symmetries, kapustin2017-higher-symmetry}.
Unlike conventional (zero-form) symmetries, higher symmetries do not act everywhere in space, but on subdimensional manifolds.
For example, the Kitaev honeycomb model is an exactly solvable model of topological order~\cite{kitaev2006-anyons}, whose solvability stems from an exact one-form symmetry which physically corresponds to conserving emergent fluxes. Its solution shows how even a nearest-neighbor spin Hamiltonian can provably host fractionalized excitations and emergent gauge fields, providing a concrete realization of exotic gapped and gapless quantum matter \cite{wen2004-qft-many-body,sachdev2023-quantum-phases}.

However, many nearest-neighbor models with exact higher-form symmetry are spin models, just like the Kitaev honeycomb model, whereas many systems are inherently fermionic due to having electrons as the underlying microscopic degrees of freedom. The Hubbard model~\cite{hubbard1963-electron-correlations} at half-filling is a natural setting to embed a spin model, as the charge degrees of freedom are frozen out at large Hubbard repulsion $U$, leaving one spin degree of freedom on each site~\cite{macdonald1988-t-u-expansion,Auerbach1994}. Interacting fermionic systems, however, are notoriously difficult to solve. At the same time, the Hubbard model serves as a paradigmatic model for strongly correlated electron systems and has been extensively investigated using a wide range of analytical and numerical methods~\cite{arovas2022-hubbard-review,essler2005-1d-hubbard}. The identification of solvable Hubbard models, could help shed light on the physics of these fermionic systems. In that pursuit, it would be of interest to understand when generalized symmetries arise in Hubbard models, as they could aid in finding such solutions, as they do in spin models.

These motivations lead to three natural questions:
\begin{enumerate}[label=\textbf{(Q\arabic*)}, ref=Q\arabic*, leftmargin=3em, itemsep=2pt, topsep=4pt]
  \item\label{q:parent} \emph{Given a spin model, can we systematically find a parent Hubbard model that reduces to it in the Mott limit while retaining its symmetries exactly at all $U$?}
  \item\label{q:solvable} \emph{Can these exact (and potentially higher-form) symmetries make the interacting Hubbard model tractable, for example by allowing sign-free quantum Monte Carlo, ideally with a complexity that is provably polynomial in system size}?
  \item\label{q:physics} \emph{In addition to tractability, can these exact symmetries give rise to qualitatively new physics, even in the Mott phase upon accounting for charge fluctuations?}
\end{enumerate}
In this work, we answer these three questions affirmatively in a constructive way.

To answer question~(\ref{q:parent}) in full generality, we show that one can prescriptively find a \emph{parent} Hubbard Hamiltonian that reduces to the desired spin model in the Mott limit while retaining its symmetries exactly at all $U$. To answer question~(\ref{q:solvable}), we show that with an exact higher-form symmetry, many of these Hubbard models become solvable (e.g., for a $d$-form symmetry in $d$ spatial dimensions); even if the model is not solvable, it may be \emph{tractable} (specifically, for a $(d-1)$-form symmetry), meaning that we can study them using sign-free quantum Monte Carlo. 
In fact, in those cases one only needs to simulate an unfrustrated transverse-field Ising model, which is provably of polynomial complexity~\cite{bravyi2015-stoquastic-mc,bravyi2017-ferromagnets-simulation}.

To answer question~(\ref{q:physics}), we show that while the symmetries carry over to the Hubbard model, their anomalies need not: an anomalous symmetry of the spin model can become non-anomalous in the Hubbard model, and the anomaly re-emerges only below the charge gap.
For Kitaev-type models, this yields a controlled Mott transition into a Kitaev spin liquid, whose gapless phase is an intrinsically gapless SPT (igSPT)\cite{thorngren2021-igspt,borla2021-gauging-kitaev-chain,wen2023-igspt-cohomology,li2024-decorated-defect-gspt,li2025-igspt-noninvertible,wen2023-holography-gspt,wen2024-holography-fermions,wen2025-holography-2plus1d,bhardwaj2025-hasse-gapless,qi2025-symmetry-taco,su2024-gspt-gauging-subgroup,ando2024-gauging-lattice,chang2022-friedel-igspt,anakru2026-igspt-dipole,ma2022-edge-dqcp,yu2026-topology-quantum-critical} with gapless physical fermions at its boundary, even though they are gapped in the bulk. A parallel companion work studies this latter phenomenon in exactly-solvable models at the expense of introducing multi-body interactions \cite{anomalybandits2026-igspt-orthogonal-metal}. Before answering the questions posed above, we need to address some preliminary concepts: what type of spin model we consider and what we mean by preserving its symmetries, as well as what kind of Hubbard model we consider.

\subsection{Setup}
\label{sec:setup}

We want to embed a general two-body spin model\footnote{All our methods straightforwardly apply to longer-range two-body spin models, but we will consider the nearest-neighbor case for simplicity.},
\begin{equation}
H_{\rm spin} = \sum_{\langle i,j \rangle} \sum_{\alpha,\beta \in \{ x,y,z \}} J_{ij}^{\alpha \beta} \sigma^\alpha_i \sigma^\beta_j,
\label{eq:Hspin}
\end{equation}
into a spinful Fermi-Hubbard model at half filling, while preserving the symmetries constructed from spin operators. For example, the classical Ising model,
\begin{equation}
H_{\rm Ising} = J\sum_{\langle i,j\rangle}\sigma^z_i\sigma^z_j,
\end{equation}
has the on-site symmetries $\sigma^z_j$ and the global spin flip $\prod_j\sigma^x_j$. In the Hubbard model, there should be a corresponding operator, constructed from fermions, that replaces the Pauli matrices. A natural candidate is the second-quantized spin operator,
\begin{equation}
\bm S_j = \sum_{s,s'} d^\dagger_{j,s}\,\bm\sigma_{s,s'}\,d_{j,s'},
\end{equation}
which commutes with the half-filled Hubbard term and reduces to the Pauli matrices on singly occupied sites, if we use the above normalization. A naive replacement of the two symmetries above would be $\sigma^z_j \to S^z_j$ and $\prod_j \sigma^x_j \to \prod_j S^x_j$. However, $\bm S_j$ obeys the Pauli algebra only on the singly occupied subspace: it annihilates empty and doubly occupied states, so that, e.g., $(S^z_j)^2$ is the projector onto single occupancy rather than the identity, and $\prod_j S^x_j$ annihilates every state with an empty or doubly occupied site. Even when an operator built from $\bm S_j$ commutes with the Hubbard model, it therefore does not generate the same symmetry group as in the spin model.
This means that we need to construct an analog of the spin operator that acts as a Pauli operator \textit{on the full Hilbert space}. Such an operator in fact exists, and we will denote it by $\bm{L}_j$ (to be introduced in Eq.~\eqref{eq:L_def} in the next section).

Once we have identified identified $\bm L_j$ as the analog of the spin operator, it remains to specify the class of Hubbard models we consider. Since a two-body spin model should arise from two-body fermionic terms, we consider half-filled Hubbard models with general nearest-neighbor hopping and pairing,
\begin{equation}
H = -\sum_{\langle i,j\rangle} \left(\Psi_i^\dagger K_{ij} \Psi_j + \text{h.c.}\right) + U \sum_j \Big( n_{j\uparrow} - \frac{1}{2} \Big) \Big( n_{j\downarrow} - \frac{1}{2} \Big),
\label{eq:Hub}
\end{equation}
where $\Psi_j = \big(d_{j\uparrow},\, d_{j\downarrow},\, \epsilon_j d_{j\downarrow}^\dagger,\, -\epsilon_j d_{j\uparrow}^\dagger\big)^T$ is the time-reversal-covariant Nambu spinor~\cite{balian1963-p-wave-pairs} and $\epsilon_j = \pm1$ is an on-site sign convention. Our construction works on all types of lattice. In later examples, we restrict to bipartite lattices for simplicity, where the Hamiltonian takes a simple form in terms of the spinful complex fermions if $\epsilon$ is chosen with opposite signs on the two sublattices. When the $K_{ij}$ matrix contains pairing terms, such models are known as BCS-Hubbard models. We prove that, for any two-body spin Hamiltonian of the form of Eq.~\eqref{eq:Hspin}, a suitable choice of $K_{ij}$ gives a Hubbard model that reduces to the spin model at large $U$ \emph{and} realizes its symmetries at all $U$.

\subsection{Outline}

The rest of the paper is structured as follows. In Sec.~\ref{sec:Embedding}, we introduce the method to embed a spin model in the Hubbard model at half filling while retaining all its symmetries. In Sec.~\ref{sec:Implications}, we elaborate on the consequences of having exact symmetry at all $U$: tractability, emergent anomalies, and the equivalence between different Hubbard parents. In Sec.~\ref{sec:Ising Model}, we demonstrate these points by embedding the classical Ising model, which yields the Falicov-Kimball model \cite{falicov1969-semiconductor-metal} and BCS variants. In Sec.~\ref{sec:Kitaev Model}, we turn to Kitaev-type models in one, two, and three dimensions. We show how the higher-form symmetry allows us to map the fermionic variables to Ising spins coupled to Majorana fermions, enabling sign-free QMC simulations. We map out the phase diagram of the 2D Kitaev model in Sec.~\ref{sec:Results} and demonstrate the gapless edge modes of the igSPT phase, which may be understood as an ``orthogonal Majorana semimetal'', in Sec.~\ref{sec:gapless edge mode}. We then show in Sec.~\ref{sec:uniqueness} that the higher-form-symmetric Kitaev parent is unique and necessarily contains pairing. In Sec.~\ref{sec:family}, we place several known Hubbard models within our framework. We conclude in Sec.~\ref{sec:conclusion}.

\section{Embedding Spin Models in Mott Limits of Hubbard Models}
\label{sec:Embedding}

In this section we develop the framework for embedding spin models of the form of Eq.~(\ref{eq:Hspin}) in the Mott limit of Hubbard models while retaining the Pauli-based symmetry of the former in the latter at all values of Hubbard repulsion. The key is to identify operators in the Hubbard model which reduce to the Pauli spin operators in the Mott limit, but retain the Pauli algebra outside this limit; these are the $\bm L$ operators alluded to in the introduction. After constructing these operators, we use a Majorana representation of the Hubbard model to show how the latter can be engineered to yield the desired spin model in the Mott limit, while retaining the the spin model's symmetries through the $\bm L$ operators.

\subsection{Generalization of Spin Operators}

Deep in the Mott limit, the relevant degree of freedom is the spin operator $\bm S_j = \sum_{s,s'} d_{j,s}^\dagger \bm \sigma_{s,s'} d_{j,s'}^{\vphantom \dagger}$ (without the usual factor $\frac{1}{2}$, so that it is Pauli-like). Away from this limit, as we discussed in the introduction, $\bm S_j$ is no longer Pauli-like: it annihilates empty and doubly occupied sites, so that $(S^\alpha_j)^2$ is the projector onto single occupancy rather than the identity. If we wish to keep the Pauli-based symmetries at arbitrary $U$, it is more natural to work with $\bm L_j$:
\begin{equation}
    \bm L_j \equiv \bm S_j + \bm \eta_j,
    \label{eq:L_def}
\end{equation}
where $\bm\eta_j$ is Yang's pseudospin, $\eta_j^+ = \epsilon_j d_{j,\uparrow}^\dagger d_{j,\downarrow}^\dagger$ and $\eta_j^z = n_j - 1$ (and $\eta_j^x = \eta_j^+ + h.c.$)~\cite{yang1989-eta-pairing,yang1990-so4-hubbard}. $\bm S$ acts only on singly-filled states, while $\bm \eta$ only acts on empty and doubly-filled states. Together, $\bm L$ is a Pauli vector independent of filling: $(L_j^\alpha)^2 = 1$ and $L_j^x L_j^y L_j^z = i$, so it is the analog of Pauli matrices in the fermionic system. Moreover, on singly occupied sites $\bm L_j = \bm S_j$, so in the Mott limit one cannot tell the difference.

\begin{figure}
    \centering
    \includegraphics[width=1\linewidth]{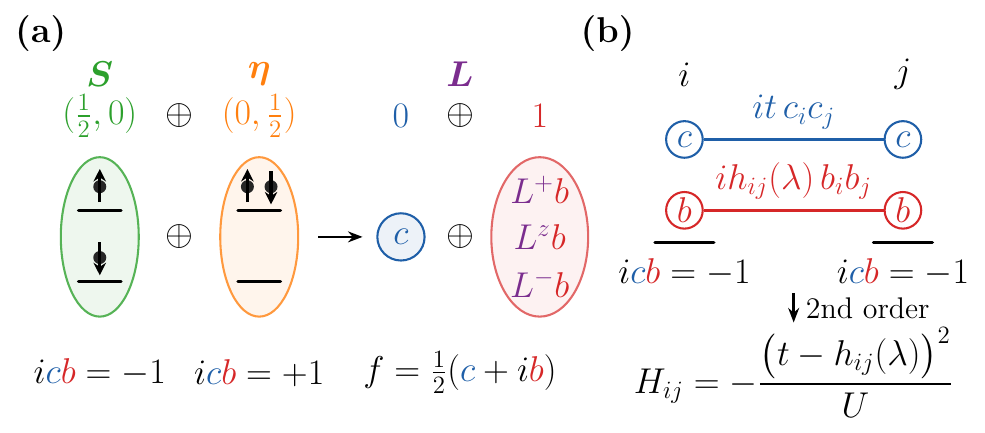}
    \caption{\textbf{Decomposing a spinful fermion and effective spin Hamiltonians.} \textbf{(a)} The spin $\bm S$ acts on the singly occupied states and the pseudo-spin $\bm\eta$ on the empty and doubly occupied ones, so $\bm L=\bm S+\bm\eta$ is a spin-$\tfrac12$ on all four states. Under $\bm L$, the four Majorana operators (which make up a spinful complex fermion operator) split into a singlet $c$ and a triplet $L^\alpha b$, i.e., a spin $\bm L$ and a spinless fermion $f$ composed of $c$ and $b$. \textbf{(b)} Each bond term flips $icb$ on both sites at cost $U$, so in the Mott limit ($icb=-1$) the bond contributes $-(t-h_{ij})^2/U$ at second order.}
    \label{fig:fermion decomposition}
\end{figure}

This suggests that a spinful fermion is a composite of the spin $\bm L_j$ and a spinless fermion, as noted in Refs.~\onlinecite{ChandlerGunn1997,OstlundGranath2006,Kumar2008}. 
We rederive this from purely symmetry-based arguments in Appendix~\ref{app:decomp}. Here we state the key result: the spinful electron operators on site $j$ are linear combinations of a Majorana $c_j$, which is a singlet under $\bm L_j$, and a triplet $b_j^\alpha = L_j^\alpha b_j$, where $b_j$ is another Majorana that also commutes with $\bm L_j$ [see Fig.~\ref{fig:fermion decomposition}(a)]:
\begin{equation}
d_{j\uparrow} = \frac{\omega_j}{2}\left(b_j^x - i b_j^y\right), \qquad
d_{j\downarrow} = \frac{\omega_j}{2}\left(i c_j - b_j^z\right),
\label{eq:d_majorana}
\end{equation}
where $\omega_j = 1$ for $\epsilon_j = +1$ and $\omega_j = -i$ for $\epsilon_j = -1$. Recall that we consider bipartite lattices for convenience, with $\epsilon_j$ of opposite signs on the two sublattices. 

Consequently, any hopping or pairing term is a combination of $i c_i c_j$, $L_i^\alpha L_j^\beta\, i b_i b_j$, and the mixed terms $L_j^\beta\, i c_i b_j$ and $L_i^\alpha\, i b_i c_j$. As we will show later, we can achieve exact symmetry without terms linear in $\bm{L}$, and sometimes the symmetry even forbids such terms. So for simplicity, we will exclude them from our Hubbard Hamiltonian. This also has the benefit that we solve the attractive case at the same time. Since terms mixing $c$ and $b^\alpha$ are absent other than the Hubbard term, we can unitarily flip its sign with the transformation $\prod_j c_j$, which reverses the sign of the $c_j$ relative to the $b^\alpha_j$, leaving all Majorana hopping terms invariant.
For the on-site terms, the Hubbard interaction is given by $U(n_{j\uparrow}-\tfrac12)(n_{j\downarrow}-\tfrac12)=\tfrac U4\, ic_jb_j$. This yields,
\begin{equation}
\begin{aligned}
  &H = \sum_{\langle i,j\rangle} \big( i t_{ij}\, c_i c_j + i h_{ij}(\lambda)\, b_i b_j \big) + \frac{U}{4} \sum_i i c_i b_i, \\
  &h_{ij}(\lambda) \equiv \sum_{\alpha,\beta} \lambda_{ij}^{\alpha\beta}\, L_i^\alpha L_j^\beta ,
\end{aligned}
\label{eq:OG}
\end{equation}
This is Eq.~\eqref{eq:Hub} written in terms of Majorana fermions ($b_j$, $c_j$) and $\bm{L}$, with the constraint that terms linear in $\bm{L}$ vanish.
Note that we have reduced the system to a spinless complex fermion and a conventional spin operator $\bm L_j$, which couple only through $h_{ij}$. This decomposition was introduced in Refs.~\onlinecite{OstlundGranath2006,Kumar2008} to rewrite the conventional Hubbard model, which is the special case $\lambda_{ij}^{\alpha\beta}=t_{ij}\delta^{\alpha\beta}$, with $h_{ij}=t_{ij}\,\bm L_i\cdot\bm L_j$; here we use it instead to design Hubbard models with prescribed symmetries. 

\subsection{Recovering the Spin Model}
\label{section: recovering spin model}
With the Hubbard Hamiltonian written in the appropriate Majorana and Pauli operators, we now show that the parameters $t$ and $\lambda$ in Eq.~\eqref{eq:OG} can always be chosen such that the Mott limit is the desired spin model. We will explain how the symmetries are preserved exactly at all $U$ in the next subsection.

For large $U$, the ground states of Eq.~\eqref{eq:OG} have $i c_j b_j = -1$ on every site, i.e., all sites are singly occupied and $\bm L_j = \bm S_j$. To find the effective Hamiltonian of the singly occupied subspace, we use perturbation theory. To stay in the singly occupied subspace, the perturbative term needs to flip the fermion parity at each site an even number of times. The bond operator, $V_{ij} \equiv i t\, c_i c_j + i\, h(\lambda)\, b_i b_j$, flips the parity of $i$ and $j$ at an energy cost $U$, so at second order each bond contributes $-V_{ij}^2/U$ [see Fig.~\ref{fig:fermion decomposition}(b)]. For simplicity, and to reduce clutter, when focusing on a single bond, we drop the bond indices on $t$ and $\lambda$, and later on $J$ in the remainder of this subsection. This does not mean we assume translation invariance. 
Expanding this using the Majorana algebra and $ic_ib_i=-1$ gives the effective Hamiltonian,
\begin{equation}
\begin{aligned}
  H_{\rm eff} &= \sum_{\langle i,j\rangle} H_{ij} + O(t^4/U^3), \\
  H_{ij} &= -\frac{\big(t-h_{ij}(\lambda)\big)^2}{U} = \frac{2t\, h_{ij}(\lambda) - h_{ij}(\lambda)^2 - t^2}{U} .
\end{aligned}
\label{eq:hJ}
\end{equation}
Using the Pauli algebra, we obtain $h(\lambda)^2 = \operatorname{tr}(\lambda\lambda^T) - 2\,h(\operatorname{cof}\lambda)$, with cof $\lambda$ being the cofactor matrix of $\lambda$. Noting that $h_{ij}(\lambda + \lambda') = h_{ij}(\lambda)  + h_{ij}(\lambda')$, we thus find that each bond is a two-spin term,
\begin{equation}
H_{ij} = h_{ij}(J) + \text{const}, \qquad J = \frac{2}{U}\left(t\lambda + \operatorname{cof}\lambda\right),
\label{eq:Jlambda}
\end{equation}
where $h_{ij}(J)$ is $h_{ij}(\lambda)$ [Eq.~\eqref{eq:OG}] with the matrix $\lambda$ replaced by $J$, and $H_{\rm eff}$ is the spin model of Eq.~\eqref{eq:Hspin}. 

Thus, the problem of finding a Hubbard model whose Mott limit yields Eq.~\eqref{eq:Hspin} reduces to solving the matrix equation Eq.~\eqref{eq:Jlambda}. Note that we can treat $t$ as a free parameter in this equation, and so one only needs to solve for $\lambda$. Whenever $J$ is single-rank (as is the case in the Ising and Kitaev examples we discuss later), this reduces to a scalar equation, which is readily solved analytically. In practice, for a generic spin model, one must solve Eq.~\eqref{eq:Jlambda} numerically. In fact, we can guarantee that a solution for $\lambda$ always exists by choosing $t^2 \gg U\|J\|$. The details of the derivation are given in Appendix~\ref{app:solving_lambda}, but, in brief, the argument is that choosing $t^2 \gg U\|J\|$ makes $\lambda$ small in a self-consistent iterative solution of Eq.~\eqref{eq:Jlambda}, and ensures that the iterative solution converges to an exact solution for $\lambda$.
So it is always possible to find a Hubbard model whose effective Hamiltonian in the Mott limit realizes the desired spin model, with $\bm{L}_j$ replacing the roles of the spin $\bm{\sigma}_j$.

\subsection{Symmetry Inheritance}
The Hubbard Hamiltonian of Eq.~\eqref{eq:OG} with $t$ and $\lambda$ chosen to realize the spin model at large $U$ naturally realizes its symmetries in this limit. We now show that these symmetries are preserved exactly at all values of $U$ as well, except for finely tuned cases which one can always avoid. This is captured by the following theorem:

\begin{theorem}{Symmetry inheritance}{inherit}
For every two-body spin model $H_{\rm spin}$, Eq.~\eqref{eq:Jlambda} has a solution $(t,\lambda)$ for which every bond-wise symmetry of $H_{\rm spin}$, with the Pauli operators replaced by $\bm L_j$, is an exact symmetry of the Hubbard model of Eq.~\eqref{eq:OG} at all $U$. In fact this holds for all generic solutions.
\end{theorem}

Since $c_j$ and $b_j$ commute with $\bm L_j$, any operator built from $\bm L$ that commutes with every $h_{ij}(\lambda)$ is an exact symmetry of the Hubbard model at any $U$. It therefore suffices to show that $h_{ij}(\lambda)$ has the same symmetries as $h_{ij}(J)$. By Eqs.~\eqref{eq:hJ} and \eqref{eq:Jlambda}, $h_{ij}(J)$ is a function of $h_{ij}(\lambda)$, so every symmetry of the Hubbard model is also a symmetry of the spin model. To show that the spin model does not have \emph{more} symmetries than the Hubbard model, we argue that $h_{ij}(J)$ does not exhibit more degeneracies than $h_{ij}(\lambda)$.

Indeed, suppose $h_{1,2}$ are two eigenvalues of $h_{ij}(\lambda)$. Then, by Eq.~\eqref{eq:hJ}, the difference of the corresponding eigenvalues of $h_{ij}(J)$ is readily found to be $(h_1-h_2)(2t-h_1-h_2)/U$. Hence, $h_{ij}(J)$ obtains an additional degeneracy only when $h_{ij}(\lambda)$ has eigenvalues $h_{1,2}$ satisfying $h_1 + h_2 = 2t$. Although this is already a finely-tuned condition, we can always rule out this situation by taking $t$ large enough (recall that $t$ is a free parameter in the solution discussed in the preceding subsection). Indeed, when $\|\lambda\| \ll t$, we also have $\|h_{ij}(\lambda)\| \ll t$, allowing us to avoid an accidental degeneracy. Moreover, $\lambda$ can always be made small compared to $t$ by choosing a big enough $t$, since $\lambda \simeq \frac{U}{2t}J$.
Therefore, $h_{ij}(J)$ and $h_{ij}(\lambda)$ have the same eigenspaces, and hence the same symmetries. 

Hence every symmetry of the spin model, with the Pauli operators replaced by $\bm L$, is an exact symmetry of the Hubbard model at all $U$.
These inherited symmetries also have the same algebra as the original spin symmetries, and one important consequence is that the anomaly is inherited (or will be emergent in the Hubbard limit) in the Hubbard model as we discuss below.

\subsection{Hubbard Model in Terms of Spinful Complex Fermion}

We have seen how to embed a spin model into the Hubbard Hamiltonian written in terms of Majorana fermions, Eq.~\eqref{eq:OG}. Now we discuss what the Hubbard Hamiltonian looks like in terms of the spinful complex $d$ fermions, connecting back to the originally advertised Hamiltonian, Eq.~\eqref{eq:Hub}.
Converting the Majorana fermions in Eq.~\eqref{eq:OG} back into the physical $d$ fermions in Eq.~\eqref{eq:Hub} using Eq.~\eqref{eq:d_majorana}, we can express $K$ in terms of $t$ and $\lambda$:
\begin{equation}
K_{ij} = t_{ij} P_0 + \sum_{\alpha,\beta} \lambda_{ij}^{\alpha \beta} \sigma^\alpha P_0 \sigma^\beta .
\end{equation}
The projector $P_0 \equiv \frac{1}{4}(1 - \bm\sigma\cdot\bm\tau)$ picks out the component of $\Psi_j$ corresponding to $c_j$, while $\sigma^\alpha$ maps it to the component corresponding to $b^\alpha_j$. Here bonds are oriented from the $\epsilon=+1$ to the $\epsilon=-1$ sublattice. On non-bipartite lattices, where such an orientation is not available, the same Majorana Hamiltonian, Eq.~\eqref{eq:OG}, is obtained with the bond-dependent phase $K_{ij}\to -i\,\omega_i\omega_j^*K_{ij}$. Hence $-\Psi_i^\dagger P_0\Psi_j + \text{h.c.} = i c_ic_j$ and $-\Psi_i^\dagger\sigma^\alpha P_0\sigma^\beta\Psi_j + \text{h.c.} = i b^\alpha_ib^\beta_j$, which can be checked directly using Eq.~\eqref{eq:d_majorana}.

\section{Implications of Exact Symmetry}
\label{sec:Implications}

We have established how to construct a Hubbard model realizing the desired spin model of the form Eq.~\eqref{eq:Hspin} in its Mott limit, while retaining all the symmetries of the spin model at all values of Hubbard repulsion. Symmetries can provide powerful constraints on the physics of a system. Here we elaborate on three consequences of having exact symmetries at any $U$. In particular, we show how these symmetries can aid in (exactly) solving the Hubbard model, how anomalies of the symmetries constrain the properties of the ground states, and how we can relate different parent Hubbard Hamiltonians of the same spin model. This section serves as a broad overview, and specific examples are discussed in section Secs.~\ref{sec:Ising Model} and \ref{sec:Kitaev Model}.

\subsection{Tractability} 
\label{sec:Effective Solvability}

The first consequence of exact symmetry is that solvability can carry over from the spin model to the Hubbard model. In the Majorana form of Eq.~\eqref{eq:OG}, the Hubbard interaction is a bilinear, $\frac{U}{4}\, i c_j b_j$, and the hopping terms are bilinears dressed by the spins $\bm L_j$ through $h_{ij}(\lambda)$. All of the interaction thus enters through the coupling of the fermions to $\bm L_j$. Meanwhile, the solvability of many spin models with generalized symmetry stems from the conservation of these symmetry operators, which split the Hilbert space into sectors where the problem simplifies. By Theorem~\ref{thm:inherit}, these operators, built from $\bm L_j$, remain conserved at every $U$, so the Hubbard model splits into the same sectors. Within each sector, the conserved operators take fixed values, and the parts of $h_{ij}(\lambda)$ they fix can be replaced by numbers. 

How much of the interaction this removes depends on how local the symmetry is. If each $\bm L_j$ is fixed, as for a $d$-form symmetry (i.e., a local symmetry), the Hubbard model maps to free fermions in each sector. For a lower-form symmetry, only products of $\bm L_j$ along closed subdimensional manifolds (e.g., loops) are fixed, and part of the interacting problem remains---which sometimes nevertheless is substantially simpler than the original many-body problem.

As we will show in Section~\ref{sec:Ising Model}, the parent Hubbard models of classical spin models are exactly solvable due to the conservation of $\sigma^z$ in the spin model, which translates to on-site occupation number of one electron species. In Section~\ref{sec:Kitaev Model}, we will show that the conserved flux operators of Kitaev-type models allow us to map the Hubbard Hamiltonian into a transverse-field Ising model (TFIM) coupled to emergent 
Majorana fermions. Although the TFIM is not exactly solvable, its properties are well understood through quantum Monte Carlo. In fact, it has been proven to be of only polynomial complexity\cite{bravyi2015-stoquastic-mc,bravyi2017-ferromagnets-simulation}. It is in this sense we say the model is tractable. 

\subsection{Exact and Emergent Anomalies}
\label{sec:Emergent Anomalies}

Even if the Hubbard model is not exactly solvable, symmetry can give powerful constraints. A particularly interesting example is that of anomalous symmetries, which forbid a trivially gapped symmetric ground state: the system must spontaneously break the symmetry, be topologically ordered, or be gapless~\cite{Hooft1980,Kapustin2014,cheng2023-lsm-anomaly,zou2026-lsm-review,Barkeshli19}. Since the symmetry is exactly conserved by construction, its anomaly is expected to be preserved as well. 
However, this argument falls into two cases. 

In the first case, the presence of fermions does not lift the anomaly, and the Hubbard model exhibits the anomaly exactly. We show an example of this in Sec.~\ref{sec:Ising Model}, where the ground state spontaneously breaks the symmetry at every $U$~\cite{kennedy1986-itinerant-electron-model}. In the second case, the anomaly is lifted by the presence of fermions~\cite{wang2018-symmetry-extension}. For example, in the Kitaev honeycomb model, an open string of the one-form symmetry creates fermions at its endpoints, which cannot be condensed on their own, so the symmetry cannot be consistently gauged~\cite{chen2018-exact-bosonization,liu2024-kitaev-spin-s-anomalies,hsin2019-one-form-gauging}. 
In the Hubbard model, the same symmetry acts on a fermionic Hilbert space and is non-anomalous, since an endpoint fermion can be paired with a physical fermion to form a bosonic object, which \emph{can} be condensed. In this second case, whether the anomaly is visible therefore depends on the energy scale. Deep in the Mott regime, single-fermion excitations are gapped and the low-energy theory lies in the $(-1)^F=+1$ sector, so only $G_{\rm low}=G/\mathbb{Z}_2^F$ acts at low energies and the anomaly of the spin model re-emerges. (While we consider internal symmetries, see Ref.~\onlinecite{watanabe2015-filling-constraints} for another example beyond one dimension where crystalline anomalies of spin models are lifted in the presence of charge fluctuations.)

The second case has a further consequence. A symmetric state that satisfies a well-defined emergent anomaly must be gapless, which provides a natural mechanism for an intrinsically gapless SPT (igSPT)~\cite{thorngren2021-igspt,wen2023-igspt-cohomology}. A direct physical consequence is that, since an anomalous symmetry cannot be preserved on a physical boundary \cite{thorngren2021-anomalous-end}, the gap to the high-energy degrees of freedom must close at a symmetric boundary, even though it is open in the bulk. We will see this explicitly for Kitaev-type models in Sec.~\ref{sec:Kitaev Model}, where the gapped toric-code phase satisfies the anomaly through topological order and the gapless orthogonal Majorana semimetal realizes the igSPT; exactly solvable variants are discussed in a companion work \cite{anomalybandits2026-igspt-orthogonal-metal}.

\subsection{Equivalence between Models}
\label{sec:Equivalence}
We note that the Hubbard realization of a given spin model is not unique. For example, an on-site rotation of the spin basis yields a unitarily equivalent spin model, but can change the form of the Hubbard Hamiltonian significantly. A second type of equivalence is given by pseudospin rotations, generated by $\bm\eta$, which leave the spin model untouched but mix empty and doubly occupied states. Both types of rotations leave the physics of the spin model unchanged while possibly modifying the Hubbard Hamiltonian drastically, as captured by the following theorem:

\begin{theorem}{Equivalent parent models}{equiv}
Let $H$ be the Hubbard model of Eq.~\eqref{eq:OG}. The following on-site rotations by the matrix $R\in SO(3)$ give Hubbard models that are unitarily equivalent to $H$ at all $U$:
\begin{enumerate}[label=\textbf{\thetcbcounter.\arabic*}, ref=\thetcbcounter.\arabic*, leftmargin=*]
  \item\label{thm:equivL} \emph{Rotations of $\bm L$.} Rotating each $\bm L_i$, $\bm L_i\mapsto R_i\bm L_i$, gives a Hubbard model of the same form, with $\lambda_{ij}\mapsto  R_i^T\lambda_{ij}R_j$, whose Mott limit is the correspondingly rotated spin model, $J_{ij}\mapsto  R_i^TJ_{ij}R_j$.
  \item\label{thm:equiveta} \emph{Rotations of $\bm\eta$.} Rotating each $\bm\eta_i$, $\bm \eta_i \mapsto R_i \bm \eta_i$, leaves the Mott limit unchanged, and the symmetries of $H$ become symmetries built from the rotated operators $\bm L'_j=\bm S_j+R_j\bm\eta_j$.
\end{enumerate}
\end{theorem}

Theorems~\ref{thm:equivL} and~\ref{thm:equiveta} follow directly: $\bm L_j$ and $\bm\eta_j$ are vector operators under the rotations they generate, in the same way as Pauli matrices: $e^{-i\frac{\theta}{2}\hat n\cdot\bm L_j}\,\bm L_j\,e^{i\frac{\theta}{2}\hat n\cdot\bm L_j} = R(\hat n,\theta)\,\bm L_j$, and likewise for $\bm\eta_j$. For rotations of $\bm L$, this amounts to $\lambda_{ij}\to R_i^T\lambda_{ij}R_j$ and, for the coupling constants of the spin model, $J_{ij}\to R_i^TJ_{ij}R_j$. Although such a rotation merely rotates the basis of the spin model, it can make the Hubbard model look drastically different. This provides a unified understanding of why several previously proposed Hubbard models are equivalent. For example, we find that the Falicov-Kimball model and the exactly solvable BCS-Hubbard model of Chen, Li, and Ng (we will refer to this model as the Chen-Li-Ng model for simplicity)~\cite{chen2018-bcs-hubbard} are related by a global rotation of the spins, as shown in Sec.~\ref{sec:YY}.

Theorem~\ref{thm:equiveta} is different in nature. Since $\bm\eta_j$ annihilates singly occupied sites and only acts within the empty/doubly occupied doublet, rotating it leaves the spin model unchanged. Away from the Mott limit, however, it changes the Hamiltonian: in terms of electrons, it rotates the particle-hole index alone, which does not leave $P_0$ invariant, so the rotated kernel generally lies outside the $(t,\lambda)$ family. 
Pseudospin rotations thus define equivalence classes of unitarily equivalent Hubbard models with the same Mott limit. We will prove in Sec.~\ref{sec:Kitaev}  that a Hubbard model of the form Eq.~(\ref{eq:Hub}) realizing the Kitaev honeycomb model is unique up to pseudospin rotation. In Sec.~\ref{sec:family}, we will also see cases of Hubbard realizations of spin models unified under this framework.

\section{Ising Model: $d$-Form Symmetry}
\label{sec:Ising Model}

As an illustration of our framework, we apply it to the most fundamental example of a spin model: the Ising model in $d$ spatial dimensions. The classical Ising model has the usual zero-form spin-flip symmetry but also, importantly, a $d$-form (i.e., local) symmetry and exhibits a mixed anomaly between them. We first show that the parent Hubbard model obtained via our construction is the Falicov-Kimball model \cite{falicov1969-semiconductor-metal}, when the Ising model is written in $\sigma^z$ basis. As advertised, this parent Hubbard model inherits the symmetries of the Ising model; since one of these symmetries is a $d$-form symmetry this renders the model exactly solvable, as outlined in Sec.~\ref{sec:Effective Solvability}. Moreover the parent Hubbard model inherits the mixed anomaly of the Ising model exactly, providing a realization of one of the possibilities outlined in Sec.~\ref{sec:Emergent Anomalies}. Finally, we show how a simple rotation of the Ising Model from the $z$ basis to the $y$ basis results in a completely different-looking Hubbard model and identify it with the Chen-Li-Ng model~\cite{chen2018-bcs-hubbard}, in an application of Theorem~$2$ in Sec.~\ref{sec:Equivalence}.

\subsection{ZZ Ising Model: Falicov-Kimball}
Consider the Ising model defined on an arbitrary bipartite $d$-dimensional lattice, with Hamiltonian given by,
\begin{equation}
    H_{\rm Ising} = J\sum_{\langle i,j\rangle}\sigma_i^z\sigma_j^z \, .
\end{equation}
Note that the sum is necessarily over bonds connecting sites lying on opposite sublattices, such that the model is unfrustrated. This model is clearly solvable, as every term in the Hamiltonian commutes with every other. This model has two symmetries: the usual $\mathbb{Z}_2$ global zero-form spin-flip symmetry generated by $\prod_j \sigma^x_j$, as well as a $\mathbb{Z}_2$ $d$-form symmetry generated by $\sigma^z_j$, for $j$ running over all sites. Since the global spin flip anticommutes with each $\sigma^z_j$, the system has a mixed anomaly between the two, which forces the ground states to either be degenerate (when $J=0$) or spontaneously break the global symmetry $\prod_j \sigma^x_j$ (when $J \neq 0$).

To obtain the Hubbard parent of this model, we take $\lambda^{\alpha\beta} = \lambda\,\delta^{\alpha z}\delta^{\beta z}$ such that Eq.~\eqref{eq:hJ} then gives $h_J = -(t-\lambda\sigma_i^z\sigma_j^z)^2/U$, i.e. $J = 2t\lambda/U$. Eq.~\eqref{eq:Hub} yields the parent Hubbard Hamiltonian,
\begin{equation}
\begin{split}
H = &-\sum_{\langle i,j\rangle}\big[(t+\lambda)\, d_{i\downarrow}^\dagger d_{j\downarrow}^{\vphantom\dagger} + (t-\lambda)\, d_{i\downarrow}^\dagger d_{j\downarrow}^\dagger + h.c.\big] \\
&+ U\sum_j \big(n_{j\uparrow}-\tfrac12\big)\big(n_{j\downarrow}-\tfrac12\big),
\end{split}
\label{eq:FK}
\end{equation}
where the sum is over $i$ belonging to one of the sublattices. In the parent Hubbard model, the zero-form symmetry generator $\prod_j\sigma^x_j$ maps to $\prod_j L^x_j$, which is a particle-hole transformation: 
\begin{equation}
L^x_j\, d_{j\uparrow}\, L^x_j = \epsilon_j\, d^\dagger_{j\uparrow}, \qquad
L^x_j\, d_{j\downarrow}\, L^x_j = -\epsilon_j\, d^\dagger_{j\downarrow},
\label{eq:Lx_ph}
\end{equation}
It is straightforward to verify that \eqref{eq:FK} is invariant under this transformation. More generally, since $d^\dagger_{i\sigma} d_{j\sigma} \to d^\dagger_{j\sigma} d_{i\sigma}$ and $d_{i\sigma} d_{j\sigma} \to (d_{i\sigma} d_{j\sigma})^\dagger$ when the bonds are bipartite and $\epsilon_j$ is chosen to be opposite on the two sublattices, any half-filled Hubbard model whose hopping and pairing consist only of these terms with real coefficients has this particle-hole symmetry. The mixed anomaly then predicts that this particle-hole symmetry is spontaneously broken, which will be apparent when we discuss the ground-state wavefunction.  The $d$-form generators $\sigma^z_j$ map to $L^z_j = 2n_{j\uparrow}-1$; that is, the spin-up occupation numbers are integrals of motion, capturing the fact that the spin-up electrons are immobile. 

\begin{figure}
    \centering
    \includegraphics[width=1\linewidth]{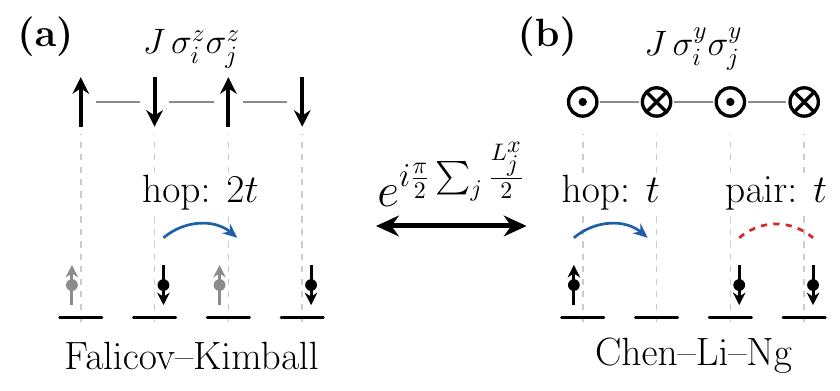}
    \caption{\textbf{Unitarily equivalent Hubbard parents of the Ising model.} (a) In the Falicov-Kimball model, a spin up corresponds to a static spin-up electron, and a spin down to a spin-down electron, which hops with amplitude $2t$; there is no pairing. (b) The Chen-Li-Ng model is just the embedding of the Ising model in the $y$ basis. Both electron species hop and pair with amplitude $t$. The unitary operator $V=e^{i\frac{\pi}{2}\sum_j L^x_j/2}$ maps $L^z_j$ to $L^y_j$, and hence (a) to (b), at every $U$; $V^\dagger$ does the converse.}
    \label{fig:Ising Equivalence}
\end{figure}

For $\lambda = t$, Eq.~\eqref{eq:FK} is the half-filled, particle-hole symmetric Falicov-Kimball model~\cite{falicov1969-semiconductor-metal}, which we refer to simply as the Falicov-Kimball (FK) model below, and $J = 2t^2/U$ is its large-$U$ Ising exchange~\cite{kennedy1986-itinerant-electron-model}: a mobile electron can virtually hop onto a neighboring site only if that site holds a frozen electron, so antiparallel neighbors gain an energy of order $(2t)^2/U$, while parallel ones are Pauli blocked [Fig.~\ref{fig:Ising Equivalence}(a)].

Crucially, the $d$-form symmetry of the parent Hubbard Hamiltonian renders it solvable at any $U$. Indeed, in each symmetry sector $L_j^z = s_j = \pm 1$, we have $h_{ij}(\lambda) = \lambda s_i s_j$, and substituting $b_j \to s_j b_j$ turns Eq.~\eqref{eq:OG} into a Hamiltonian describing \emph{free} Majorana fermions,
\begin{equation}
H_{\{s\}} = \sum_{\langle i,j\rangle}\big( i t\, c_i c_j + i\lambda\, b_i b_j \big) + \frac{U}{4}\sum_j s_j\, i c_j b_j \, .
\label{eq:FK_free}
\end{equation}
This describes mobile fermions $c$ and $b$ sitting in the static potential $Us_j / 4$. 
We see that having the exact symmetry $L^z_j$ at all $U$ allows us to decouple the spin species, which turns the Hubbard term into a bilinear. The ground state is then found by minimizing the free-fermion energy over the sectors $\{s_j\}$. For $\lambda = t$ and any $U\neq0$, the minimum is the sector in which the immobile electrons order in a checkerboard pattern~\cite{kennedy1986-itinerant-electron-model}, continuously connected to the N\'eel state of the Ising model. 
As predicted from the SSB of $\prod_j \sigma^x_j$ in the spin model, this checkerboard filling pattern spontaneously breaks particle-hole symmetry.
At $U=0$, the spin-up electrons drop out of the Hamiltonian entirely, so every configuration of $\{n_{j\uparrow}\}$ has the same energy and the ground state is extensively degenerate.

The mixed anomaly between the zero-form and $d$-form symmetries is likewise inherited exactly, as can be seen by checking the commutation relations of $L^z_j$ and $\prod_j L^x_j$. The solution above realizes both options allowed by this mixed anomaly: for $U\neq0$, the checkerboard order spontaneously breaks $\prod_j L^x_j$, while at $U=0$ the ground state is extensively degenerate.

\subsection{Family of Parent Hubbard Models through Rotation}
\label{sec:YY}

While the FK model provides one parent Hubbard model for the Ising model, it need not be the only one. With this in mind, in this subsection, we demonstrate how our embedding construction reveals novel connections between previously proposed models. Rotating the spin basis manifestly leaves the physics of the spin model unchanged. The corresponding Hubbard models, however, can look rather different, so two models that realize the same physics may not appear related,
even though they secretly are equivalent due to the unitary rotation persisting to finite $U$. 
 
As an example, consider a global rotation of the spins from $z$ to $y$ (Theorem~\ref{thm:equivL}), generated by $V = \prod_j e^{i\pi L^x_j/4} = \prod_j (1+iL^x_j)/\sqrt2$. This rotation maps $L^z_j \to L^y_j$ and commutes with $H_U$, so it maps Eq.~\eqref{eq:FK} onto the parent of $\sigma_i^y\sigma_j^y$:
\begin{align}
\notag H' = &-\sum_{\langle i,j\rangle}\big[t\, d_{i\downarrow}^\dagger \big(d_{j\downarrow}^{\vphantom\dagger} + d_{j\downarrow}^\dagger\big) + \lambda\, d_{i\uparrow}^\dagger \big(d_{j\uparrow}^{\vphantom\dagger} + d_{j\uparrow}^\dagger\big) + h.c.\big] \\
&+ U\sum_j \big(n_{j\uparrow}-\tfrac12\big)\big(n_{j\downarrow}-\tfrac12\big),
\label{eq:FKy}
\end{align}
in which each spin species has equal hopping and equal-spin pairing, and the $L_j^y$ are conserved [Fig.~\ref{fig:Ising Equivalence}(b)]. For $\lambda = t$, this is the exactly solvable BCS-Hubbard model of Ref.~\cite{chen2018-bcs-hubbard}, which is therefore unitarily equivalent to the Falicov-Kimball model at every $U$. Similarly, the Ising parents in site-dependent frames, $\lambda_{ij} = \lambda\,\hat n_i\hat n_j^T$, are special cases of the generalized Falicov-Kimball models of Ref.~\cite{li2019-generalized-fk}, as we discuss in Sec.~\ref{sec:family}. Our formalism makes the connection between these models transparent, as summarized in Table~\ref{tab:family}.

\section{Kitaev Model: $(d-1)$-Form Symmetry}
\label{sec:Kitaev Model}
\begin{figure}
    \centering
    \includegraphics[width=1\linewidth]{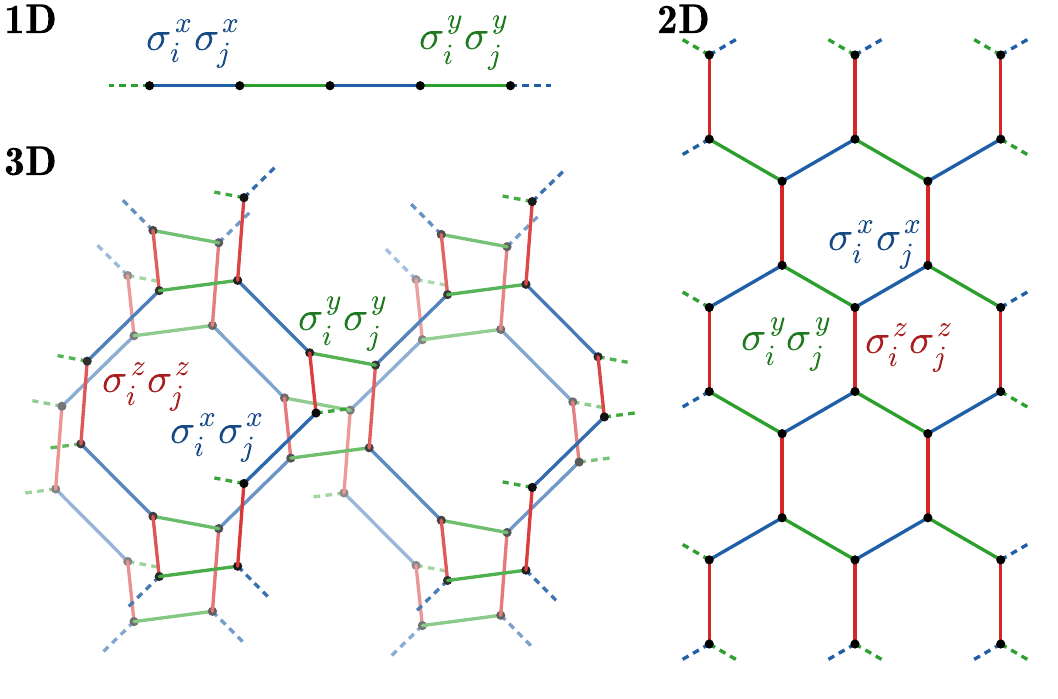}
    \caption{\textbf{Lattices for the Kitaev model in 1D, 2D (honeycomb), and 3D (hyperoctagon).} Blue, green, and red bonds carry the labels $x$, $y$, and $z$, and dashed lines indicate the continuation of the lattice. 
    }
    \label{fig:Kitaev lattices}
\end{figure}

In this section, we move on to the richer case of $d$-dimensional Kitaev models, i.e., spin models with bond-dependent Ising couplings $J_\alpha\sigma^\alpha_i\sigma^\alpha_j$, where the bonds meeting at a site carry distinct labels $\alpha\in\{x,y,z\}$. Notably, this family of models exhibit $(d-1)$-form symmetries. The 1D case corresponds to a spin chain with alternating $\sigma^x\sigma^x$ and $\sigma^y\sigma^y$ bonds~\cite{feng2007-topological}. In 2D and 3D, it is defined on any tricoordinated lattice, such as the honeycomb lattice in 2D, giving Kitaev's honeycomb model~\cite{kitaev2006-anyons}, and the hyperoctagon lattice in 3D~\cite{hermanns2014-hyperoctagon,obrien2016-classification} (see Fig.~\ref{fig:Kitaev lattices}) or the hyperhoneycomb lattice~\cite{mandal2009-3d-kitaev}. We employ our framework to construct parent Hubbard models for members of this family such that they exhibit \emph{exact} $(d-1)$-form symmetries. For convenience, we restrict to bipartite lattices.

We focus our analysis on the parent Hubbard model for Kitaev's 2D honeycomb model, where we show that the exact one-form symmetry renders the model tractable. 
Precisely, the one-form symmetry allows for a mapping to a dual set of variables in which, in a particular parameter regime, the Hamiltonian may be solved using sign-free quantum Monte Carlo (QMC) for \emph{all} values of the Hubbard repulsion. Importantly, this model realizes the second possibility of Sec.~\ref{sec:Emergent Anomalies}: while the one-form symmetry is non-anomalous, at low energies in the Mott regime, where single fermion excitations are gapped out, the one-form symmetry exhibits an emergent anomaly. Following the analysis of Ref.~\cite{anomalybandits2026-igspt-orthogonal-metal}, the gapless phase of the Kitaev model realized in this Mott regime provides a realization of an intrinsically gapless SPT (igSPT). In particular, this phase may be understood as an \emph{orthogonal Majorana semimetal} (OMSM), a neutral version of an orthogonal metal \cite{nandkishore2012-orthogonal-metals}. We confirm the topological nature of this phase by showing the physical fermions become gapless at an edge, even though they are gapped in the bulk. 
\subsection{General Construction}
\label{sec:General Construction Kitaev}

\begin{figure}
    \centering
    \includegraphics[width=1\linewidth]{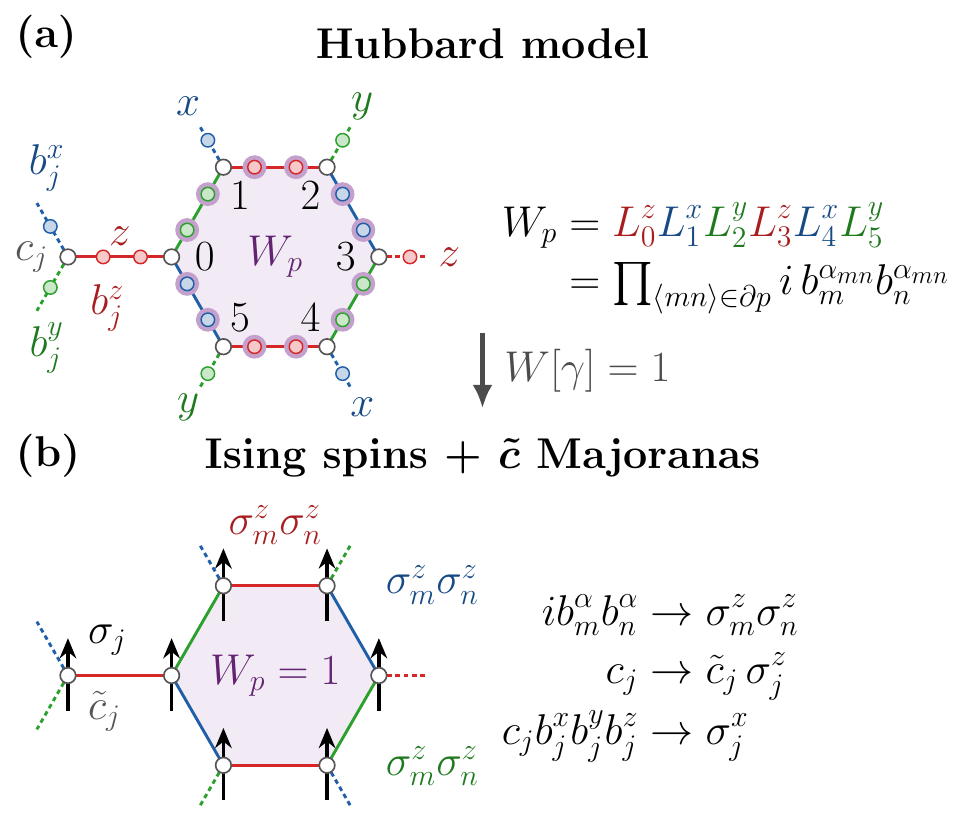}
    \caption{\textbf{Fermion decomposition and $W_p$ plaquette operator on the Kitaev honeycomb model.} (a) Decomposition of a spinful fermion into $c$ and $b^\alpha$ Majorana fermions and the plaquette operator $W_p$. (b) The mapped Ising spins $\bm{\sigma}$ and $\tilde{c}$ fermions in the sector $W[\gamma]=1$, which contains the ground state.}
    \label{fig:Kitaev Plaquette}
\end{figure}

On the family of lattices described above, the Kitaev model reads,
\begin{equation}
    H_{\rm K} = \sum_{\langle i,j\rangle_\alpha} J_\alpha \sigma_i^\alpha\sigma_j^\alpha .
\end{equation}
To realize the parent Hubbard Hamiltonian, we take $h_{ij} = t_\alpha L_i^\alpha L_j^\alpha$ on $\alpha$ bonds 
such that
Eq.~\eqref{eq:Jlambda} gives $J_\alpha = 2tt_\alpha/U$. Using $L_i^\alpha L_j^\alpha\, i b_i b_j = i b_i^\alpha b_j^\alpha$, Eq.~\eqref{eq:OG} becomes
\begin{equation}
H = \sum_{\alpha}\sum_{\langle i,j\rangle_\alpha} \big( i t\, c_i c_j + i t_\alpha\, b^\alpha_i b^\alpha_j \big) + \frac{U}{4}\sum_j c_j b_j^xb_j^yb_j^z .
\label{eq:HKitaev}
\end{equation}
Note that each $\alpha$ bond is thus the Falicov-Kimball bond of Eq.~\eqref{eq:FK}, rotated to the frame $\alpha$. 
To identify the symmetries of this model,  
recall that an $\alpha$ bond, $L^\alpha_iL^\alpha_j$, commutes with only on-site quantities built from $L^\alpha$. Since bonds of all three types meet at every site, no on-site quantity survives. What survive as symmetries are Kitaev's loop operators, defined for any closed loop $\gamma$ on the lattice as,
\begin{equation}
    W[\gamma] = \prod_{j\in\gamma} L_j^{\alpha_j}, \label{eq:Kitaev_loop_L}
\end{equation}
with $\alpha_j$ the label of the bond leaving $\gamma$ at $j$. They commute with every $h_{ij}$, and hence with $H$ at any $U$. For an elementary plaquette $p$, we write $W_p \equiv W[\partial p]$ [see Fig.~\ref{fig:Kitaev Plaquette} (a)]; every contractible loop is a product of plaquette operators, and the $W[\gamma]$ generate the $\mathbb{Z}_2$ $(d-1)$-form symmetry. 

We can also write the $(d-1)$-form symmetry in terms of the $b^\alpha$ Majorana fermions. Using $L^x = -iL^yL^z$ and $b^\alpha = L^\alpha b$, we have $L^x = -i\,b^y b\,b^z b = -i\,b^y b^z$, and cyclic permutations thereof. Therefore, each $L^{\alpha_j}_j$ appearing in Eq.~\eqref{eq:Kitaev_loop_L}, where $\alpha_j$ labels the bond at $j$ that is not in $\gamma$, is a product of the two $b$'s on the bonds of $\gamma$ at site $j$. Regrouping these by bonds gives
\begin{equation}
W[\gamma] = \prod_{\langle m,n\rangle_\alpha\in\gamma} i\,b^\alpha_m b^\alpha_n,
\end{equation}
which is written manifestly in terms of the Majorana operators. Indeed, note the similarity in form to the plaquette operators in the Kitaev honeycomb spin model \cite{kitaev2006-anyons}.

Let us briefly recall Kitaev's original solution of the spin model. Each spin is represented by four Majoranas, $\sigma^\alpha_j = i b^\alpha_j c_j$, acting on an enlarged Hilbert space; physical states satisfy the constraint $D_j = b^x_j b^y_j b^z_j c_j = 1$. These Majorana fermions are exactly the singlet and triplet states mentioned in Sec.~\ref{sec:Embedding}. The Hamiltonian becomes $H_{\rm K} = -\sum_{\langle i,j\rangle_\alpha} J_\alpha\, i u_{ij}\, c_i c_j$, 
with link variables $u_{ij} = i b^\alpha_i b^\alpha_j$. 
These commute with $H_{\rm K}$, so they can be replaced by numbers, leaving free Majoranas $c_j$ hopping in a static $\mathbb{Z}_2$ gauge field. The $u_{ij}$ themselves are not physical: they do not commute with $D_j$, and only their gauge-invariant products around closed loops, $W[\gamma] = \prod_{\langle i,j\rangle\in \gamma} u_{ij}$, are physical conserved quantities.

In our Hubbard model, the same Majoranas appear, but now as the physical electron operators rather than as a representation in an enlarged Hilbert space. The bond terms $i b^\alpha_i b^\alpha_j$ in Eq.~\eqref{eq:HKitaev} are exactly Kitaev's link variables $u_{ij}$, and $W[\gamma]$ is again their product around $\gamma$ [see Fig.~\ref{fig:Kitaev Plaquette}(a)]. Note that $u_{ij}$ enters additively here, whereas in Kitaev's solution it multiplies the $c$ hopping; the latter form emerges at second order in the Mott limit, through the cross term $\propto (2tt_\alpha/U)\, u_{ij}\, i c_i c_j$. The other difference lies in the constraint: $D_j = i b_j c_j$ is now the Hubbard term itself, imposed energetically rather than by projection, which is to say, the Gauss law is imposed softly. 
It flips the three links at $j$, so the $u_{ij}$ are no longer conserved, and only the loop operators $W[\gamma]$ remain as an exact $(d-1)$-form symmetry. In the Mott limit, the Hubbard term enforces $D_j = 1$ and Kitaev's solution is recovered.

Previously studied Kitaev-Hubbard models~\cite{duan2003-spin-exchange,hassan2013-algebraic-spin-liquid,faye2014-kitaev-hubbard,liang2014-kitaev-hubbard,dong2023-kitaev-hubbard,mohammadi2024-kitaev-hubbard} can also realize the Kitaev spin model at large $U$, but their fluxes are conserved only at leading order in $t/U$, and their phase diagrams have been studied with approximate methods, such as cluster perturbation theory and its variants~\cite{hassan2013-algebraic-spin-liquid,faye2014-kitaev-hubbard}, slave-particle mean-field theories~\cite{liang2014-kitaev-hubbard,mohammadi2024-kitaev-hubbard}, and fermionic tensor networks~\cite{dong2023-kitaev-hubbard}, or with quantum Monte Carlo (QMC) that suffers from a sign problem~\cite{mohammadi2024-kitaev-hubbard}. These approaches suffer from various issues: they are often biased, mean-field approximations are uncontrolled, and spin liquid phases are typically inferred from the absence of magnetic order rather than identified directly. 
In contrast, our tractable 
models can be studied in a completely controlled, unbiased manner and the spin liquid phase can be directly identified from the ground state wavefunction. On the other hand, these models conserve charge, whereas ours contains pairing terms; we show in Sec.~\ref{sec:uniqueness} that this is unavoidable for an exact one-form symmetry, and compare the two constructions in Sec.~\ref{sec:family}.

\subsection{Tractability} 
\label{sec:Kitaev Solvability}
Unlike the parents of the Ising models, Eq.~\eqref{eq:HKitaev} is not manifestly solvable.
Nevertheless, we now show that we can invoke the one-form symmetry to effect one more change of variables to recast the Hamiltonian in a more tractable form.
In particular, in 2D, this model will become amenable to a solution via QMC in a certain parameter regime.
We first note that we expect the ground state to be in the flux-free sector, i.e., the sector for which $W[\gamma]=1$ for all curves $\gamma$, in analogy with the Kitaev model. After the change of variables, we will argue that the ground state indeed belongs in this sector for small $t$. 

In this flux-free sector and in any spatial dimension, we can perform a mapping of the one-form symmetric operators to emergent Majoranas $\tilde {c}_m$ and Ising spins $\sigma_m$, with both defined on the sites of the lattice, using the following rules (See Fig.~\ref{fig:Kitaev Plaquette}):
\begin{subequations}
\label{eq:mapping}
\begin{align}
\text{on an $\alpha$-bond:}\quad & i b^\alpha_m b^\alpha_n \ \to\ \sigma^z_m \sigma^z_n ,\\
\text{on any site:}\quad & c_n \ \to\ \tilde{c}_n \sigma^z_n ,\\
\text{on any site:}\quad & P_n \ \to\ \sigma^x_n .
\end{align}
\end{subequations}
One can confirm that the operators after the map satisfy the same algebra as those before the map. 
In 1D, the same rules apply with two additional remarks. Since each site has only two bonds, $b^z_j$ belongs to no bond and enters only through $P_j$;
the only flux constraint comes from the non-contractible loop around a periodic lattice. 
The conserved bond operators, $L^y_jL^y_{j+1}$ on $x$ bonds and $L^x_jL^x_{j+1}$ on $y$ bonds, then anticommute on neighboring bonds. They act only on the degenerate space generated by $b^z_j$, so every level of the mapped Hamiltonian is degenerate.

However, for all dimensions the operators after the map exhibit a $\mathbb{Z}_2$ gauge redundancy generated by the operator $G \equiv (-1)^{\tilde F} \prod_{n} \sigma^x_n$, where $(-1)^{\tilde F}$ is the fermion parity of the $\tilde c$ fermions. 
This sends $\sigma^z \mapsto - \sigma^z$ and $\tilde c \mapsto - \tilde c$, which manifestly leaves the operators on the right hand side of Eq.~\eqref{eq:mapping} invariant.
The physical, gauge-invariant Hilbert space can be identified by considering the mapping of the fermion parity operator:
\begin{equation}
\prod_{n} P_n = \eta \Big(\prod_{n} c_n\Big)
  \prod_{\langle m,n\rangle_\alpha} \big(i b^\alpha_m b^\alpha_n\big), \quad \eta = \pm 1 \, ,
\end{equation}
where $\eta$ is a system size dependent sign factor that comes from moving all the $c$'s to the front and pairing up $b$'s into $ib^\alpha_m b^\alpha_n$. Under the mapping in Eq.~\eqref{eq:mapping}, this equation becomes: 
\begin{equation}
\prod_{n} \sigma^x_n = \eta \Big(\prod_{n} \tilde c_n \sigma^z_n\Big)
  \Big(\prod_{n} \sigma^z_n\Big) = \eta\,(-1)^{\tilde F}
\end{equation}
The physical subspace $\mathcal{H}_{\text{ph}s}$ is therefore defined by the gauge constraint,
\begin{equation}
G\ket{\xi} = \eta \ket{\xi}\ \text{for}\  \ket{\xi}\in\mathcal{H}_{\text{ph}s}
\end{equation}
and the projector to the physical Hilbert space is then,
\begin{equation}
    \mathcal{P}_{\rm phys} = \frac{1 + \eta\, G}{2}. \label{eq:projection}
\end{equation}

Using this mapping, we can exactly rewrite Eq.~\eqref{eq:HKitaev} as
\begin{subequations}
\begin{align}
H &= H_{\rm TFIM} + H_{\rm matter} \tag{\theparentequation} \label{eq:HIsing} \\
H_{\rm TFIM} &= \sum_{\alpha=x,y,z}\sum_{\langle i,j\rangle_\alpha} t_\alpha \sigma^z_i \sigma^z_j + \frac{U}{4}\sum_j \sigma^x_j, \\[4pt]
H_{\rm matter} &= t \sum_{\langle i,j\rangle} \sigma^z_i \sigma^z_j \, (i\tilde c_i \tilde c_j).
\end{align}
\end{subequations}
The spectrum can be solved in terms of these variables. To obtain the wavefunction, we simply project back to the physical Hilbert space with $\mathcal{P}_{\text{phys}}$.
Having completed this mapping, we can now argue that the ground state must lie in the flux-free sector. In 2D and 3D, applying this mapping in other flux sectors gives frustrated TFIMs, whose ground-state energy cannot be lower than that of the unfrustrated one~\cite{Crosson_2020}, so for small $t$ the ground state lies in the flux-free sector. In 1D with open boundaries, there is no flux to select; with periodic boundaries, the same argument selects the ring sector in which the Ising chain is unfrustrated.

Let us now describe the sense in which this mapping renders the model tractable. 
When $t$ is smaller than any energy scale set by the Ising sector, $H_{\rm TFIM}$ and $H_{\rm matter}$ decouple: the Ising spins form a transverse-field Ising model (TFIM), free of the sign problem, with antiferromagnetic couplings $t_\alpha$ and field $U/4$, while the $\tilde c_j$ hop with amplitude $t\langle\sigma_i^z\sigma_j^z\rangle$. 
In the ordered phase, $c_j = \sigma_j^z\tilde c_j$ is a
\emph{physical} Majorana fermion (i.e. a superposition of the physical electrons and holes). In the disordered phase, single physical fermions are gapped, while 
$\tilde c_j$ remains as the emergent Majorana fermion of Kitaev's spin liquid: deep in this phase $\langle\sigma_i^z\sigma_j^z\rangle \simeq -2t_\alpha/U$, so their hopping $-2tt_\alpha/U$ is precisely that of Kitaev's solution with $J_\alpha = 2tt_\alpha/U$. Due to the bipartiteness, the antiferromagnetic TFIM is unitarily equivalent to a ferromagnetic one, which allows polynomial time simulation \cite{bravyi2015-stoquastic-mc,bravyi2017-ferromagnets-simulation}. We will leverage this tractability of the model to map out the phase diagram of the 2D Kitaev parent Hubbard model later in this section. 

\subsection{1D: Critical Kitaev Chain}

As a warm-up, let us first discuss the parent Hubbard Hamiltonian for the 1D Kitaev model.
We take the chain with alternating $x$ and $y$ bonds, $H_{\text{spin}} = J\sum_k (\sigma_{2k-1}^x\sigma_{2k}^x + \sigma_{2k}^y\sigma_{2k+1}^y)$; under a Jordan-Wigner transformation, this model maps to a critical Majorana chain~\cite{feng2007-topological}. For simplicity, we have chosen $J_x=J_y$. The parent Hamiltonian is then:
\begin{equation}
\begin{split}
H = {}&-\sum_j \Big[ t\, d_{j\downarrow}^\dagger \big(d_{j+1,\downarrow}^{\vphantom\dagger} + s_j d_{j+1,\downarrow}^\dagger\big) \\
&+ t_K\, d_{j\uparrow}^\dagger \big(d_{j+1,\uparrow}^{\vphantom\dagger} - d_{j+1,\uparrow}^\dagger\big) + \text{h.c.}\Big] \\
&+ U\sum_j \big(n_{j\uparrow}-\tfrac12\big)\big(n_{j\downarrow}-\tfrac12\big),
\end{split}
\end{equation}
with $s_j = +1$ ($-1$) on $x$ ($y$) bonds and $J = 2tt_K/U$. At $U=0$, the spin-up electrons form a Kitaev chain 
at its dimerized point. 
With only two bonds per site, we do not have any local flux operators. However, we do have the $x$ and $y$ bond operators, $L_j^y L_{j+1}^y$ on $x$ bonds and $L_j^x L_{j+1}^x$ on $y$ bonds, as generators of local symmetries, as they commute with the Hamiltonian; adjacent $x$ and $y$ bond operators anticommute.

When $t$ is small compared with the energy gap of $H_\text{TFIM}$, $H_{\text{TFIM}}$ and $H_{\text{matter}}$ effectively decouple. $H_{\text{TFIM}}$ is the transverse-field Ising chain~\cite{pfeuty1970-transverse-field-ising}, so for $t\to0$ the Mott transition is at $U_c = 4t_K$ (see Fig.~\ref{fig:phase_diagram_isotropic}), and the Ising gap is $|U - 4t_K|/2$. $H_{\text{matter}}$ then gives a gapless Majorana mode on both sides of the transition. Below the Mott transition, the Ising sector is ordered, and the $c$ Majoranas are gapless and described by the Majorana conformal field theory (CFT) with central charge $1/2$. Above the Mott transition, $\bm{\sigma}$ is paramagnetic, and its gap gives the excitation gap of the $c$ Majoranas. The gapless excitations are now the $\tilde{c}$; because the physical fermion excitations are gapped out, the low energy theory is purely bosonic, and is thus described by the Ising (rather than Majorana) CFT, which again has central charge $1/2$. 
These phases are robust away from the Mott transition point: the Ising sector is protected by its gap in both the ordered and paramagnetic phases, while the gapless Majorana mode is protected by translation symmetry, which in the isotropic case forbids a bilinear mass term, and all interaction terms are RG irrelevant.

\subsection{2D: Kitaev Honeycomb Model}
\label{sec:Kitaev}

As a more nontrivial application of our framework, we turn to the 2D
Kitaev honeycomb model. In terms of the spinful complex fermions, the Hubbard model is simply the FK model \eqref{eq:FK} or its rotated version for each bond direction: 
\begin{equation}
\begin{split}
H = &-\sum_{\langle i,j\rangle_x}\Big[\,t\big(d^\dagger_{i\uparrow}d^{\vphantom\dagger}_{j\uparrow} + d^\dagger_{i\uparrow}d^\dagger_{j\uparrow}\big)\\
&\qquad\quad + t_x\big(d^\dagger_{i\downarrow}d^{\vphantom\dagger}_{j\downarrow} - d^\dagger_{i\downarrow}d^\dagger_{j\downarrow}\big) + \text{h.c.}\Big]\\
&-\sum_{\langle i,j\rangle_y}\Big[\,t\big(d^\dagger_{i\uparrow}d^{\vphantom\dagger}_{j\uparrow} + d^\dagger_{i\uparrow}d^\dagger_{j\uparrow}\big)\\
&\qquad\quad + t_y\big(d^\dagger_{i\downarrow}d^{\vphantom\dagger}_{j\downarrow} + d^\dagger_{i\downarrow}d^\dagger_{j\downarrow}\big) + \text{h.c.}\Big]\\
&-\sum_{\langle i,j\rangle_z}\Big[\,(t+t_z)\,d^\dagger_{i\uparrow}d^{\vphantom\dagger}_{j\uparrow}\\
&\qquad\quad + (t-t_z)\,d^\dagger_{i\uparrow}d^\dagger_{j\uparrow} + \text{h.c.}\Big]\\
&+U\sum_j \Big(n_{j\uparrow}-\frac12\Big)\Big(n_{j\downarrow}-\frac12\Big),
\end{split}
\end{equation}
As mentioned in Sec.~\ref{sec:Emergent Anomalies}, the one-form symmetry of the Kitaev honeycomb model is anomalous, and therefore, in the Mott limit, we expect the gapless phase to be an igSPT with protected boundary modes. Using the mapping discussed in Sec.~\ref{sec:Kitaev Solvability},
the phase diagram of the Hubbard model is tractable with QMC in the regime where $t$ is smaller than all energy scales set by the Ising sector, and we investigate it in the following.

\subsubsection{Phase Diagram}
\label{sec:Results}
 
We first note that the form of the Hamiltonian in Eq.~\eqref{eq:HIsing} suggests four different phases in the QMC-tractable
regime based on the behavior of the spin and fermionic sectors.
In particular, the TFIM is antiferromagnetic (AF) at small $U$ and paramagnetic (PM) at large $U$.\footnote{Note that the AF order \emph{does not} yield a ground state degeneracy since, as described above, under the mapping of Eq.~\eqref{eq:mapping} we must also apply the projection Eq.~\eqref{eq:projection}, which selects out one of the AF ground states. }   
The fermionic sector, independently, can be either gapped or gapless. 
We explain the phenomenology of these phases in the following. We first describe the isotropic case, $t_\alpha \equiv t_K$, where we can invoke known results on the TFIM on the honeycomb lattice and then describe the general, anisotropic case afterwards.

\begin{figure}
    \centering
    \includegraphics[width=\linewidth]{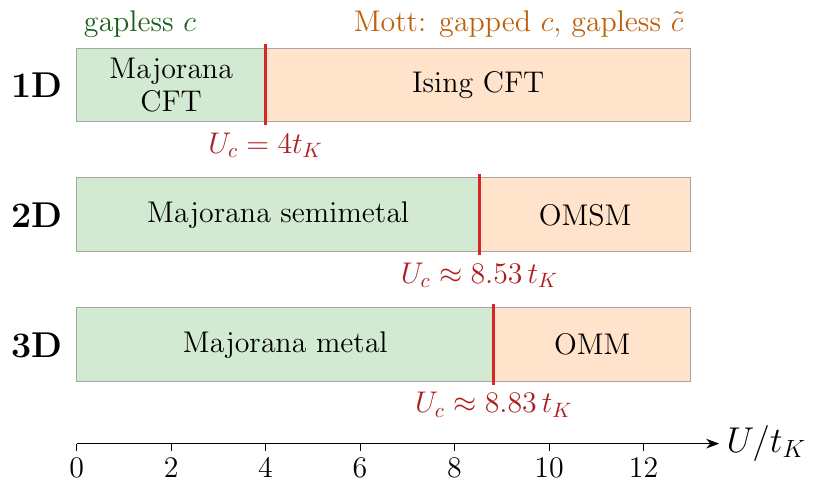}
    \caption{\textbf{Single-parameter phase diagram for the isotropic 1D, 2D, and 3D Kitaev parent Hubbard models}. Here, $U$ is the Hubbard repulsion, and isotropy implies $t_\alpha \equiv t_K$. 
    In 1D, the gapless Majorana CFT (central charge $=\tfrac12$) of the $c$ Majoranas at small $U$ becomes an Ising CFT (central charge $=\tfrac12$) at large $U$, whose fermionic quasiparticles are the  $\tilde c$ Majorana fermions. The 2D model
    exhibits an exotic Mott transition between a Majorana semimetal and an orthogonal Majorana semimetal (OMSM). 
    Similarly, the 3D model exhibits a transition between a Majorana metal and an orthogonal Majorana metal (OMM).
    The green region marks the phase with gapless $c$, while the orange region marks the phase where $c$ are gapped while the emergent $\tilde{c}$ are gapless. 
    }
    
    \label{fig:phase_diagram_isotropic}
\end{figure}

\textbf{Isotropic Couplings.} 
In the case of isotropic couplings, $t_\alpha \equiv t_K$, the TFIM on the honeycomb lattice is known to exhibit a phase transition at $U_c \approx 8.53\,t_K$~\cite{blote2002-transverse-ising}. 
The fermionic sector remains gapless throughout, forming a single Majorana cone. Without any further computation, we may thus conclude that tuning $U$ induces an exotic Mott transition between the following two phases, as shown in Fig.~\ref{fig:phase_diagram_isotropic}. 

\textit{(i) Majorana semimetal (AF, gapless):} In the AF regime, we find the fermions can form a Majorana cone. Indeed, the sublattice symmetry of the  Hamiltonian forces the system to be at half-filling such that 
the system forms a Majorana semimetal. That is, although the $U(1)$ symmetry is explicitly broken, the Majorana fermions can still transport heat.

\textit{(ii) Orthogonal Majorana semimetal (PM, gapless):} When the fermions are gapless in the PM regime, we realize the analogue of ``Phase B'' of the Kitaev model. Importantly, while the \emph{emergent} fermions are gapless, single \emph{physical} fermion excitations remain gapped. This phase thus corresponds to an \emph{orthogonal Majorana semimetal} (OMSM), as the gapless fermion excitations have zero overlap with the physical fermions. 
This is a $U(1)$ broken version of the orthogonal metal proposed in Ref.~\cite{nandkishore2012-orthogonal-metals}. 
Indeed, in the PM regime, $\langle \sigma^z\rangle = 0$ and thus the overlap of the emergent fermions, $\tilde{c}$, with the physical fermions, $c=\tilde{c}\sigma^z$ vanishes. 
A single physical fermion excitation is therefore gappped because it creates an Ising excitation alongside $\tilde{c}$. 
We may also understand this orthogonal metal as a gapless topological phase protected by the one-form symmetry, as we describe in the following subsection.

\begin{figure}
    \centering
    \includegraphics[width=1\linewidth]{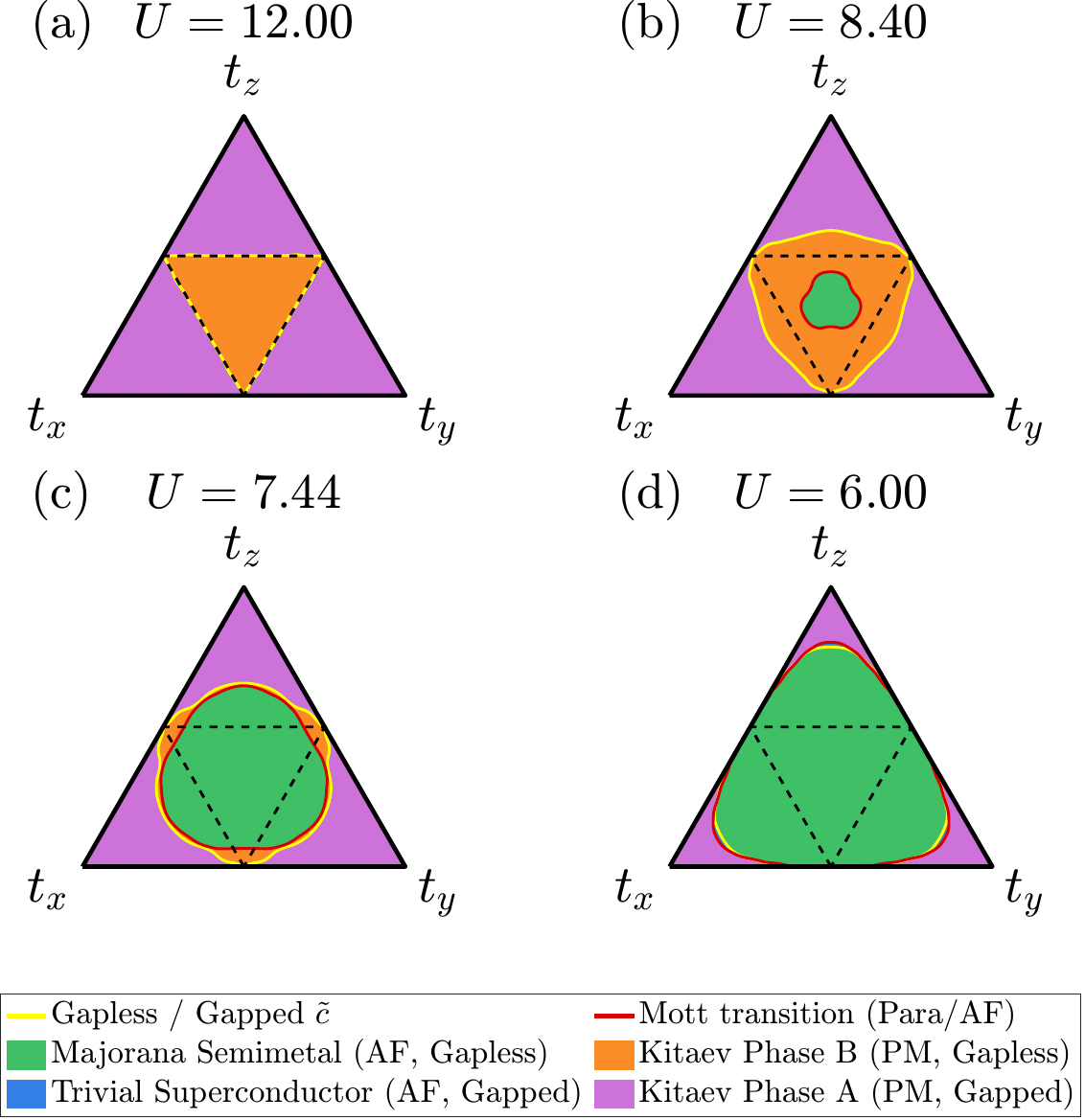}
    \caption{ \textbf{Slices of the 1-form symmetric Kitaev-Hubbard phase diagram at $U = 12.00$, $8.40$, $7.44$ and $6.00$}. Each triangle shows the plane $t_x + t_y + t_z = 3$, with the corners labeling the dominant coupling. Colors indicate the four phases, distinguished by whether the Ising sector is antiferromagnetic (AF) or paramagnetic (PM) and whether the fermionic sector is gapped or gapless: Kitaev phase A (PM, gapped), Kitaev phase B (PM, gapless), Majorana semimetal (AF, gapless) and trivial insulator (AF, gapped). Red lines mark the Ising (Mott) transition and yellow lines the boundary between gapped and gapless fermionic sectors. Dashed lines show the phase boundaries of the Kitaev honeycomb model, which the diagram approaches as $U \to \infty$.}
    \label{fig:phase_diagram}
\end{figure}

\begin{figure}
    \centering
    \includegraphics[width=1\linewidth]{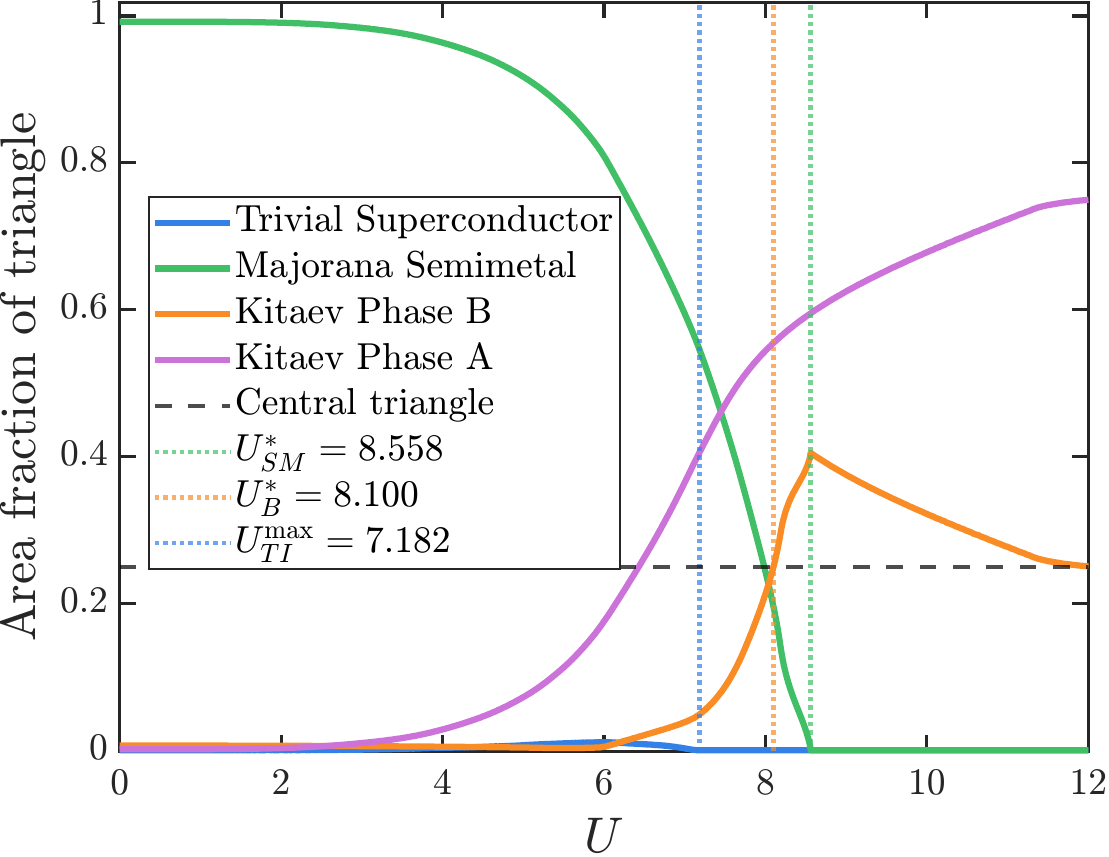}
    \caption{\textbf{Fraction of the triangle occupied by each phase as a function of $U$.} The dashed horizontal line marks $1/4$, the fraction occupied by phase B (the central triangle) in the Kitaev honeycomb model at $U = \infty$. The Majorana semimetal first appears below $U^*_{\rm SM} = 8.558$ (dotted green line). Phase B occupies more than its $U=\infty$ fraction down to $U^*_{\rm B} = 8.100$ (dotted orange line), so intermediate repulsion enlarges phase B. The blue dashed line marks $U = 7.2$, below which the trivial superconductor phase appears.}
    \label{fig:AreaOfPhase}
\end{figure}

\textbf{Anisotropic Couplings.}
Turning on anisotropic couplings, i.e. allowing the $t_\alpha$ to be unequal, lets us access two new phases in addition to the above. In addition to the Ising sector exhibiting ordered and disordered regimes, the fermionic sector can be gapped out, giving rise to the following two phases:

\textit{(iii) Trivial Superconductor (AF, gapped)}:
In this phase, both the local $c$ Majoranas and the emergent $\tilde{c}$ Majoranas are gapped. We thus obtain a trivial superconductor, as $U(1)$ charge conservation is explicitly broken by the pairing terms. Indeed, since $\langle \sigma^z \rangle \neq 0$ in this phase, the $\tilde{c}$ fermions have overlap with the $c$ fermions and therefore do not describe fractionalized excitations. The gap is caused by strong anisotropy of the $t_\alpha$, which suppresses the Ising correlations, and hence the effective fermion hopping on the weak bonds. As $U$ is lowered, the Ising correlations saturate more easily, so a stronger anisotropy is needed and this phase moves towards the vertices of the triangle, as seen in Fig.~\ref{fig:phase_diagram}(d).

\textit{(iv) Toric Code (PM, gapped):} The PM regime is adiabatically connected to the strong-$U$ limit in which we realize the Kitaev model. When the fermions are gapped, we thus realize ``Phase A'' of the Kitaev model, which exhibits the topological order of the toric code \cite{kitaev-2003-fault-tolerant}. This state is therefore gapped and exhibits Abelian anyonic excitations. Indeed, because $\langle \sigma^z \rangle = 0$ in this PM phase, the low-energy $\tilde{c}$ have vanishing overlap wit the physical $c$ fermions, and thus describe \emph{fractionalized} excitations.

In this case of anisotropic couplings, we can no longer appeal to established results to map out the phase diagram.
So, as noted above, 
we numerically solve the spin sector using QMC, specifically the Stochastic Series Expansion (SSE) algorithm, on the TFIM~\cite{sandvik1999-operator-loop-update, sandvik2019-sse-methods-review}, while the fermionic sector is treated using exact diagonalization. 
We consider linear system sizes of six and ten unit cells (72 and 200 sites) and scan through different values of $(t_x, t_y, t_z)$ and $U$. 
The critical value of $U$ at which the Ising transition occurs can be extracted using the scaling collapse of the Binder ratio~\cite{binder1981-blockdist, binder1987-finitesize}.
Additional details of our analysis are presented in Appendix \ref{app:numerics}.
We present the results of our numerical analysis in
Fig.~\ref{fig:phase_diagram}, which shows slices of the phase diagram at several values of $U$, and in Fig.~\ref{fig:AreaOfPhase}, which shows the fraction of the $(t_x,t_y,t_z)$-triangle occupied by each of the four phases as a function of $U$.

We see that at large $U$, in the Mott limit, the Ising sector is paramagnetic, and the fermionic sector is gapped or gapless depending on the relative strengths of the $t_\alpha$. The phase diagram then reproduces that of the Kitaev honeycomb model~\cite{kitaev2006-anyons} [Fig.~\ref{fig:phase_diagram}(a)], as guaranteed by our construction. The three outer triangles lie in the gapped, toric code phase, corresponding to Phase A of the Kitaev model. 
Similarly, the central triangle is the analogue of the gapless Phase B of Kitaev's model, corresponding to the OMSM described above.
As $U$ is lowered, the Ising sector eventually orders and new phases appear. Below $U \approx 8.6$, a Majorana semimetal emerges at the center of the triangle [Fig.~\ref{fig:phase_diagram}(b)]. Interestingly, as shown in Fig.~\ref{fig:AreaOfPhase} down to $U \approx 8.1$, the OMSM occupies a larger region than at $U = \infty$, even though its center has already turned into the Majorana semimetal. This suggests this phase may be easier to realize at intermediate rather than infinite repulsion. On further lowering $U$, the Majorana semimetal grows and swallows the OMSM [Fig.~\ref{fig:phase_diagram}(c)], which disappears entirely below $U \approx 6$. Only the toric code phase then survives near the corners, until it too is absorbed by the Majorana semimetal. 
In addition, a narrow sliver of the trivial insulator appears for $U < 7.2$ [Fig.~\ref{fig:phase_diagram}(d)]. 

\textbf{Robustness.} 
Let us emphasize that although the tractability
of our model via QMC relied on the fine-tuned choice of parameters $t$ and $\lambda^{\alpha \beta}$, we expect the phase diagram to be qualitatively similar even as we deviate from this choice (including deviations that break the one-form symmetry). 
Indeed, the trivial superconductor and the toric code phases are protected by their gaps to small perturbations of the Hamiltonian. 
As for the gapless phases, their Majorana cones are protected from a mass by an antiunitary sublattice symmetry, complex conjugation combined with the fermion parity of one sublattice, which maps every Majorana on one sublattice to itself and on the other to minus itself. Since the Hubbard model contains only hopping and pairing between opposite sublattices, this symmetry holds for any choice of parameters, and it forbids the same-sublattice terms that would gap the cones; symmetric perturbations can only shift them in momentum space~\cite{montambaux2009-merging}. Interactions among the Majoranas, such as $\tilde c^4$ terms, are irrelevant at a Dirac point~\cite{herbut2006-graphene-honeycomb}.

\subsubsection{Gapless Edge Modes of the OMSM}
\label{sec:gapless edge mode}
As shown in the companion work Ref.~\onlinecite{anomalybandits2026-igspt-orthogonal-metal} (which focuses on exactly-solvable cases with multi-body interactions), the fact that the OMSM is symmetric under a one-form symmetry which has an emergent anomaly implies that it is topological. In particular, a physical boundary which preserves the one-form symmetry (i.e. open one-form symmetry generators that terminate on the boundary are symmetries of the Hamiltonian) must be gapless. Since the bulk is already gapless, it is not surprising the boundary is too. 

However, while it is the emergent fermions which are gapless in the bulk, the \emph{physical fermions} become gapless on the edge. This is the case as anomalous symmetries cannot be preserved on a physical boundary; hence the anomaly must be canceled out by the gap to the high-energy degrees of freedom (including, in particular, the physical fermion excitations) closing at the boundary. While these general arguments were presented in Ref.~\onlinecite{anomalybandits2026-igspt-orthogonal-metal}, our goal in the remainder of this section is to confirm these field-theoretic predictions in the context of our microscopic Kitaev-type model.

\begin{figure}
    \centering
    \includegraphics[width=0.85\linewidth]{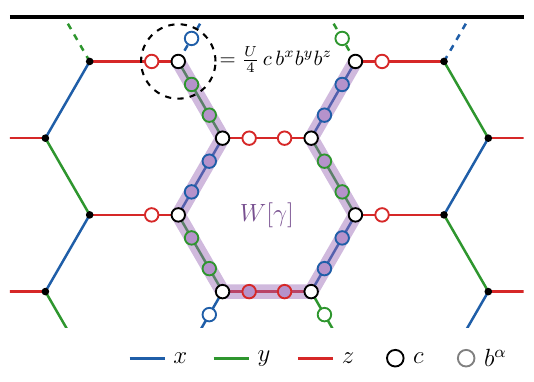}
    \caption{\textbf{Termination of a one-form symmetry}. An open one-form symmetry string terminating at the armchair boundary is highlighted in purple. At a boundary site where the string ends, the operator $c\,b^x b^y b^z$ anticommutes with the string. }
    \label{fig:symmetry_termination}
\end{figure}

Consider the honeycomb lattice with a boundary, as in Fig.~\ref{fig:symmetry_termination}, where we have chosen the ``armchair'' boundary for concreteness. We must first understand how enforcing a one-form symmetric boundary constrains the possible terms in the boundary Hamiltonian.
Let us first work in the $(c,b^\alpha)$ Majorana description of Eq.~\eqref{eq:HKitaev}.
As shown in Fig.~\ref{fig:symmetry_termination}, an open one-form symmetry string terminating on a boundary site $m$ contains a single Majorana
$b^\alpha_m$ there, and therefore anticommutes with the local fermion parity
$P_m = c_m b^x_m b^y_m b^z_m$. 
Enforcing the one-form symmetry thus forces us to remove the Hubbard term on boundary sites. 

We can then perform the map to the Ising description of Eq.~\eqref{eq:mapping} by again restricting to the one-form symmetric subspace (in the boundary and bulk).
In this description, the boundary Ising spins then experience no transverse field,
so each boundary $\sigma^z_m$ commutes with the Hamiltonian. The  boundary spins are nevertheless coupled through virtual processes involving the paramagnetic bulk.
Since the boundary $\sigma^z_m = \pm 1$ are conserved, they act as static classical fields on the bulk. For $t_\alpha \ll U$, the bulk spins are polarized along $\sigma^x_n = -1$, and flipping one costs $U/2$. On the armchair edge, the boundary sites come in pairs joined by a $z$-bond, so neighboring boundary spins $m$ and $m+1$ within such a pair are coupled directly at first order, $t_z\sigma^z_m\sigma^z_{m+1}$. Neighboring pairs are instead connected through two bulk sites $n_1$ and $n_2$, via the path of an $x$-, a $z$- and a $y$-bond. The Ising terms $t_x\sigma^z_m\sigma^z_{n_1}$, $t_z\sigma^z_{n_1}\sigma^z_{n_2}$ and $t_y\sigma^z_{n_2}\sigma^z_{m+1}$ flip $\sigma^x_{n_1}$, both bulk spins, and $\sigma^x_{n_2}$, respectively, so applying all three returns the bulk to its ground state. Summing over the six orderings, with intermediate energies $U/2$ for one flipped spin and $U$ for two, gives the third-order energy shift
\begin{equation}
  \delta E = \frac{16\,t_x t_y t_z}{U^2}\, \sigma^z_m \sigma^z_{m+1}.
\end{equation}
Summing over the edge yields
\begin{equation}
\begin{split}
  H_{\rm edge} &= \sum_{k} \Big( t_z\, \sigma^z_{2k-1}\sigma^z_{2k} + J_{\rm edge}\, \sigma^z_{2k}\sigma^z_{2k+1} \Big),\\
  J_{\rm edge} &= \frac{16\,t_x t_y t_z}{U^2},
\end{split}
\end{equation}
a classical Ising chain with alternating antiferromagnetic couplings between neighboring boundary spins, which lie on opposite sublattices.

\begin{figure}
    \centering
    \includegraphics[width=0.85\linewidth]{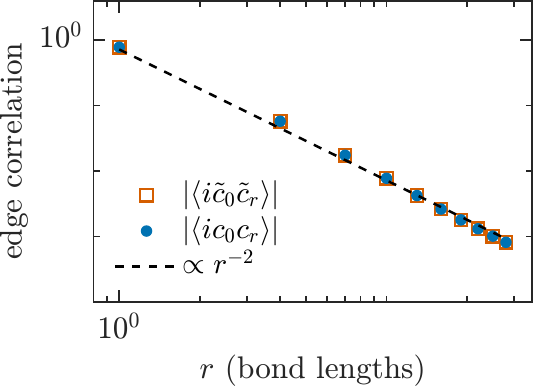}
    \caption{\textbf{Correlation function for boundary $c$ Majorana fermions}. Opposite-sublattice correlations
    $|\langle i c_0 c_r\rangle|$ and $|\langle i\tilde c_0\tilde c_r\rangle|$ along  edge of a
    $41\times 40$ cylinder, periodic along the edge. We choose a ``armchair" termination for the edge.
    Since
    $\langle c_0 c_r\rangle = \langle\tilde c_0\tilde c_r\rangle\langle\sigma^z_0\sigma^z_r\rangle$ on the boundary and the
    boundary spins order, $\langle\sigma^z_0\sigma^z_r\rangle\simeq 1$,  the boundary $c$ fermions inherit the
    correlations of $\tilde c$, and the two curves coincide. 
    The dashed line is the expected $1/r^2$  decay, showing that the boundary $c$ fermions are gapless.
    }
    \label{fig:EdgeCorrelation}
\end{figure}

Since the boundary $\sigma^z_m$ are conserved,
the boundary spins order and $\langle \sigma^z_m \sigma^z_{m+r} \rangle$ approaches a nonzero
constant at large separation (equal to one in the ordered ground state), in contrast to its
exponential decay in the bulk. Meanwhile, the emergent Majorana fermions $\tilde c$ are
gapless, so $\langle \tilde c_m \tilde c_n \rangle$ decays algebraically as dictated by the bulk spectrum. Because the boundary
$\sigma^z_m$ are conserved, we have the following exact factorization for physical fermions along the edge,
\begin{equation}
\langle c_m c_{m+r} \rangle = \langle \tilde c_m \tilde c_{m+r} \rangle
\langle \sigma^z_m \sigma^z_{m+r} \rangle \;\propto\; \langle \tilde c_m \tilde c_{m+r} \rangle \, .
\end{equation}
The two-point correlator of the gapless fermions in the bulk decays as $1/r^2$ and thus one expects the same decay on the boundary. In the case of graphene, the boundary decay depends on the choice of edge termination. For an ``armchair'' boundary, the decay is indeed $1/r^2$, as shown in Fig.~\ref{fig:EdgeCorrelation}. For a zig-zag boundary, sublattice symmetry along the edge enforces a flat band; adding next-nearest-neighbor hopping lifts this degeneracy, yielding a linearly dispersing mode.
In either case, the physical $c$ Majorana fermions are therefore gapless at the edge, while they remain gapped
in the bulk, confirming the field theoretic prediction.

\subsection{3D Kitaev Model}

Finally, we briefly discuss the application of our framework to a 3D Kitaev model.
On the hyperoctagon lattice, Kitaev's model has a Majorana Fermi surface~\cite{hermanns2014-hyperoctagon,obrien2016-classification}, and Eq.~\eqref{eq:HIsing} applies unchanged, in the zero-flux sector that also hosts the ground state of Kitaev's model. The Ising sector is now a three-dimensional transverse-field Ising model with three neighbors per site, whose critical field is expected to lie between the honeycomb value, $h_c = 2.1325\,J$~\cite{blote2002-transverse-ising}, and the Bethe-lattice value, $h_c \simeq 2.232\,J$~\cite{krzakala2008-path-integral}. 
This places $U_c$ between $8.53\,t_K$ and $8.93\,t_K$, and our QMC simulation with 216 and 512 sites gives $U_c = 8.83\ t_K$, as shown in Fig.~\ref{fig:phase_diagram_isotropic}. 
For $U < U_c$, the electrons have a Majorana Fermi surface; for $U > U_c$, the same Fermi surface belongs to the emergent $\tilde{c}$ Majoranas, which we call the orthogonal Majorana metal (OMM).

\subsection{Uniqueness and Unavoidability of Pairing}
\label{sec:uniqueness}
The parent Hubbard model of Eq.~\eqref{eq:HKitaev} contains explicit pairing terms, whereas previously studied Kitaev-Hubbard models~\cite{duan2003-spin-exchange,hassan2013-algebraic-spin-liquid,faye2014-kitaev-hubbard,liang2014-kitaev-hubbard,dong2023-kitaev-hubbard,mohammadi2024-kitaev-hubbard} conserve charge but conserve the fluxes only at leading order in $t/U$. This raises two natural questions. Is our parent model merely one of many Hubbard models with an exact one-form symmetry, and could a different choice avoid the pairing? We now show that, within the family of Eq.~\eqref{eq:OG}, the answer to both is no. Exact flux conservation fixes the parent model up to the pseudospin rotations of Theorem~\ref{thm:equiveta}, and this unique parent necessarily breaks charge conservation. The pairing is therefore the price one must pay for an exact one-form symmetry at finite $U$.
\begin{theorem}{Uniqueness of the Kitaev parent}{kitaevunique}
Let $H$ be a Hubbard model of the form of Eq.~\eqref{eq:OG} whose Mott limit is the Kitaev model $H_{\rm K}$, and whose fluxes $W_p$ (in 1D, the bond operators $L^y_jL^y_{j+1}$ and $L^x_jL^x_{j+1}$), built from $\bm L_j$, are conserved at all $U$. Then on every $\alpha$ bond, $h_{ij}(\lambda) = \lambda_\alpha L^\alpha_i L^\alpha_j$ with $\lambda_\alpha = UJ_\alpha/2t$. Up to the choice of $t$ and the pseudospin rotations of Theorem~\ref{thm:equiveta}, the parent Hubbard model of $H_{\rm K}$ is unique.
\end{theorem}

Proof: Since $c_j$ and $b_j$ commute with $\bm L$, and the fermion bilinears $i b_i b_j$ on different bonds are independent operators, $[W_p, H]=0$ requires $[W_p, h_{ij}(\lambda)]=0$ for every bond separately. Consider an $\alpha$ bond $(i,j)$. Among the fluxes through $i$, there is one that does not contain this bond: it runs through the other two bonds at $i$ and therefore acts on $i$ as $L^\alpha_i$, without involving $j$. Each term $\lambda^{\mu\nu} L^\mu_i L^\nu_j$ with $\mu\neq\alpha$ anticommutes with $L^\alpha_i$, so its coefficient must vanish; the same argument at $j$ gives $\nu=\alpha$. Hence $h_{ij} = \lambda_\alpha L^\alpha_i L^\alpha_j$. Since this $\lambda$ has rank one, $\operatorname{cof}\lambda=0$, and Eq.~\eqref{eq:Jlambda} gives $J_\alpha = 2t\lambda_\alpha/U$. The exact symmetry thus fixes the parent Hamiltonian. 

The same argument also shows that the terms linear in $\bm L$, which we dropped in Eq.~\eqref{eq:OG}, must vanish: a loop through the $\beta$ bond at $j$ leaves $j$ along a bond $\alpha\neq\beta$, so it acts on $j$ as $L^\alpha_j$, which anticommutes with any single $L^\beta_j$. Exact flux conservation therefore fixes the nearest-neighbor hopping and pairing terms completely, and the parent of the Kitaev model is unique up to the choice of $t$ and a pseudospin rotation (Theorem~\ref{thm:equiveta}). The remaining question to ask is whether pseudospin rotations can remove pairing terms. The answer is no:

\begin{theorem}{Unavoidability of pairing}{pairing}
The parent Hubbard model of the Kitaev model necessarily contains pairing terms: it cannot conserve charge, even after a global pseudospin rotation.
\end{theorem}

Proof: Pseudospin rotations are generated by $\sum_j \hat n\cdot\bm\eta_j$, which acts on the particle-hole index of $\Psi_j$ as $\hat n\cdot\bm\tau$. Writing the kernel of an $\alpha$ bond as $K_\alpha = \frac14\big[(t+\lambda_\alpha)\openone - (t+\lambda_\alpha)\sigma^\alpha\tau^\alpha - (t-\lambda_\alpha)\sum_{\beta\neq\alpha}\sigma^\beta\tau^\beta\big]$, one finds that $K_\alpha$ commutes with $\hat n\cdot\bm\tau$ only if $t=\lambda_\alpha$ and $\hat n=\hat\alpha$, i.e., an $\alpha$ bond conserves only $\eta^\alpha$. Since bonds with different labels meet at every site, no single $\hat n$ is conserved by all bonds. Hence, within this family, a Hubbard model whose Mott limit is the Kitaev model cannot have both an exact one-form symmetry and $U(1)$ charge conservation: one must give up either exact flux conservation or charge conservation.

\section{Known Models within our Framework}
\label{sec:family}

Finally, we give a review of known models that can be captured with our framework. Several well-known Hubbard models are members of the family of Eq.~\eqref{eq:OG}, as summarized in Table~\ref{tab:family}. 

\begin{table*}
\caption{\textbf{Known Hubbard models as parents of spin models.} The $\sigma^y\sigma^y$ and $\sigma^z\sigma^z$ rows for the Ising model, and the two XXZ rows with different easy axis, are related by $e^{i\frac{\pi}{2}\sum_j L^x_j/2}$ at every $U$ (Theorem~\ref{thm:equivL}). The last column lists the quantities conserved at all $U$; $n_{j\uparrow}=\tfrac12(1+L^z_j)$, and $N_\uparrow$ and $N_\downarrow$ correspond to $\sum_j L^z_j$ and $\sum_j(S^z_j - \eta^z_j)$. Besides the inherited symmetries of the spin model (Theorem~\ref{thm:inherit}), whenever $\lambda^{\alpha\alpha} = t$ and $\lambda^{\alpha \beta}=0$ for $\alpha \neq \beta$, the parent has an additional conserved U(1), $\sum_j(S^\alpha_j - \eta^\alpha_j) = -i\sum_j c_j b^\alpha_j$, which rotates $c_j$ into $b^\alpha_j$ and is not inherited from the spin model. The Ising-type rows conserve on-site quantities and are exactly solvable, while the XXZ rows conserve only global quantities.}
\label{tab:family}
\begin{ruledtabular}
\renewcommand{\arraystretch}{1.15}
\begin{tabular}{llll}
Spin model at $U=\infty$ & Parent & Known as & Conserved at all $U$ \\
\hline
$\sigma^z\sigma^z$ & $\lambda = t\,\hat z\hat z^T$ & Falicov-Kimball~\cite{falicov1969-semiconductor-metal,kennedy1986-itinerant-electron-model} & $n_{j\uparrow}$, $N_\downarrow$ \\
$\sigma^z\sigma^z$ & $\lambda = \lambda_z\hat z\hat z^T$, $\lambda_z\neq t$ & FK with $p$-wave pairing & $n_{j\uparrow}$ \\
$\sigma^y\sigma^y$ & $\lambda = t\,\hat y\hat y^T$ & Chen-Li-Ng, $t'=\Delta$~\cite{chen2018-bcs-hubbard} & $L^y_j$, $\sum_j(S^y_j-\eta^y_j)$ \\
XXZ, easy axis $y$ & $\lambda = \mathrm{diag}(a,t,a)$ & Chen-Li-Ng, general $\Delta$ & $\sum_j L^y_j$, $\sum_j(S^y_j-\eta^y_j)$ \\
XXZ, easy axis $z$ & $\lambda = \mathrm{diag}(a,a,t)$ & mass-imbalanced Hubbard~\cite{duan2003-spin-exchange} & $N_\uparrow$, $N_\downarrow$ \\
Ising, site-dependent frames & $\lambda_{ij} = \lambda\,\hat n_i\hat n_j^T$ & special cases of generalized FK models~\cite{li2019-generalized-fk} & $\hat n_j\cdot\bm L_j$ \\
\end{tabular}
\end{ruledtabular}
\end{table*}

Besides the Falicov-Kimball and Chen-Li-Ng models of Sec.~\ref{sec:Ising Model}, the Heisenberg model gives the ordinary Hubbard model: for $\lambda = t\,\openone$ the kernel is proportional to the identity, $K_{ij} = t\,\openone$, and the $SU(2)$ generated by $\sum_j \bm L_j$, together with the $SU(2)$ generated by the total pseudospin $\sum_j \bm\eta_j$, gives its $SO(4)$ symmetry~\cite{yang1990-so4-hubbard}. The easy-axis XXZ model along $z$, $\lambda = \mathrm{diag}(a,a,t)$, gives the Hubbard model with spin-dependent hopping~\cite{duan2003-spin-exchange}, which interpolates between the Hubbard ($a=t$) and Falicov-Kimball ($a=0$) models. Rotating its axis to $y$ with Theorem~\ref{thm:equivL} gives the Chen-Li-Ng model~\cite{chen2018-bcs-hubbard}, with hopping $t'$ and equal-spin pairing $\Delta$ for both spin species, where $t=(t'+\Delta)/2$ and $\lambda=\mathrm{diag}(a,t,a)$ with $a=(t'-\Delta)/2$. These examples illustrate that, for models that conserve a pseudospin $U(1)$, whether pairing appears depends on the frame: an $L$-rotation about $z$ conserves charge, while one about an axis perpendicular to $z$ mixes particles and holes. Members without such a $U(1)$, such as the Ising parent at $|t|\neq|\lambda|$ or the Kitaev parent (Theorem~\ref{thm:pairing}), contain pairing in every frame.

The parent Hubbard Hamiltonians of the Ising-type models are examples of the generalized Falicov-Kimball models of Li, Chen and Ng~\cite{li2019-generalized-fk}. Writing each site in terms of four Majoranas, they show that a Hubbard model is exactly solvable if, in some local frame, only two of the four Majoranas on each site appear in the inter-site terms, since the bilinear of the remaining two is then conserved on every site. In our language, this conserved bilinear is $\hat n_j\cdot\bm L_j$ for some local axis $\hat n_j$ (up to pseudospin rotations), which reduces to $\hat n_j\cdot\bm\sigma_j$ in the Mott limit. Within single-orbital Hubbard models, these generalized Falicov-Kimball models are thus Hubbard models whose Mott limit is an Ising model in site-dependent frames, with the conserved $\hat n_j\cdot\bm L_j$ as its lifted symmetries; those without singlet-triplet mixing terms, which are odd in $\bm L$, are exactly the Ising parents of Eq.~\eqref{eq:OG}.

The Kitaev parent lies outside this class. On each site, the three bonds use the three Majoranas $b^x$, $b^y$, $b^z$, and the singlet hopping uses $c$, so the bonds involve all four Majoranas, and no local frame can reduce this number, since local frame changes act linearly and are invertible on the four Majoranas of a site. Hence no on-site bilinear is conserved, and only the loop products, the fluxes, survive. This is the precise sense in which the Kitaev parent is tractable 
rather than exactly solvable: each flux sector corresponds to fermions coupled to a quantum Ising model rather than free fermions in a classical background (see Sec.~\ref{sec:General Construction Kitaev}). It is also why the Kitaev parent can undergo a Mott transition at finite $U$ into a symmetric spin liquid (see Sec.~\ref{sec:Results}), whereas the half-filled Falicov-Kimball model on any bipartite lattice orders in a checkerboard pattern for all $U>0$, with a charge gap and hence no metal-insulator transition~\cite{kennedy1986-itinerant-electron-model} (see Sec.~\ref{sec:Ising Model}). 

Finally, it is instructive to compare our construction with the Kitaev-Hubbard models studied previously~\cite{duan2003-spin-exchange,hassan2013-algebraic-spin-liquid,faye2014-kitaev-hubbard,liang2014-kitaev-hubbard,dong2023-kitaev-hubbard,mohammadi2024-kitaev-hubbard}. These are Hubbard models with spin-selective hopping,
\begin{equation}
H_{\rm KH} = -\sum_{\alpha}\sum_{\langle i,j\rangle_\alpha} \Big[ d_i^\dagger \Big(\frac{t + t'\sigma^\alpha}{2}\Big) d_j + {\rm h.c.} \Big] + U\sum_j n_{j\uparrow}n_{j\downarrow},
\label{eq:HKH}
\end{equation}
where $d_j = (d_{j\uparrow}, d_{j\downarrow})^T$ and the spin dependence of the hopping on an $\alpha$ bond is along $\hat\alpha$. At large $U$ and half filling, Eq.~\eqref{eq:HKH} reduces to the Kitaev-Heisenberg model, which becomes the pure Kitaev model at $t'=t$~\cite{hassan2013-algebraic-spin-liquid}. At this point, the hopping matrix $t(1+\sigma^\alpha)/2$ is a projector: on an $\alpha$ bond, only electrons with spin up along $\hat\alpha$ can hop, while those with spin down along $\hat\alpha$ are frozen. Each $z$ bond is therefore a Falicov-Kimball bond, and the $x$ and $y$ bonds are its copies with the spin quantization axis rotated to $\hat x$ and $\hat y$.

Our parent model is built from the same Falicov-Kimball bond, but copied to the $x$ and $y$ bonds by $L$-rotations rather than spin rotations (Sec.~\ref{sec:General Construction Kitaev}). The two choices agree on the Mott subspace, where $\bm\eta_j$ annihilates every state and $\bm L_j = \bm S_j$, so both models reduce to the same Kitaev model at order $t^2/U$. They differ on empty and doubly occupied sites, which spin rotations leave untouched but $L$-rotations mix through $\bm\eta_j$. These states enter as virtual intermediate states at higher orders, so only the $L$-rotated copies conserve the fluxes at all orders, whereas in Eq.~\eqref{eq:HKH} flux-breaking terms appear at order $t^4/U^3$~\cite{hassan2013-algebraic-spin-liquid}. Conversely, spin rotations conserve charge, while $L$-rotations about $\hat x$ and $\hat y$ mix particles and holes and generate the pairing in Eq.~\eqref{eq:HKitaev}. The previously studied Kitaev-Hubbard models and our parent model thus realize the two sides of the trade-off of Theorem~\ref{thm:pairing}: Eq.~\eqref{eq:HKH} keeps charge conservation and conserves the fluxes only perturbatively, while our parent model keeps the fluxes exact at the cost of charge conservation.

\section{Conclusion}\label{sec:conclusion}

In this work, we developed a systematic framework allowing us to address the three questions posed in the Introduction. For question~(\ref{q:parent}), we introduced a formalism for embedding any two-body spin model into the Mott limit of a Hubbard model while retaining all of its bond-wise symmetries at every value of the Hubbard repulsion. The key step is to identify the operator $\bm L_j = \bm S_j + \bm\eta_j$, which acts as a Pauli operator on all four states of a site and decomposes each electron into a spin and a spinless fermion. 

To address question~(\ref{q:solvable}), we showed that the inherited symmetries make the solution of the Hubbard model \emph{tractable}. For Ising-type models, whose symmetry is $d$-form, the Hubbard parent is exactly solvable, and our framework places several known models, including the Falicov-Kimball, Chen–Li–Ng models, and generalized Falicov-Kimball models, within a single family (Sec.~\ref{sec:family}). For $d$-dimensional Kitaev-type models, whose symmetry is $(d-1)$-form, the Hubbard parent is unique up to pseudospin rotations and the choice of the singlet hopping $t$, since exact flux conservation forces each $\alpha$ bond to couple only $L^\alpha_iL^\alpha_j$ (Theorem~\ref{thm:kitaevunique}); this parent maps exactly onto a transverse-field Ising model coupled to emergent Majorana fermions, which renders it tractable with sign-free quantum Monte Carlo in certain parameter regimes. Using this, we located an exotic Mott transition into a Kitaev spin liquid in one, two, and three dimensions, and mapped out the phase diagram of the honeycomb model for anisotropic couplings over a range of $U$.

Finally, for question~(\ref{q:physics}), we found that when the symmetries of the spin model have \emph{anomalies}, they are either realized exactly in the parent Hubbard model or are \emph{lifted} by the presence of fermionic degrees of freedom and re-emerge at low energies in the Mott limit. Examples of the first scenario were provided by the Hubbard parents of $d$-dimensional Ising models. The latter have a mixed anomaly between a zero-form spin flip symmetry and a $d$-form local symmetry, which is retained by the Hubbard parents. As a consequence, the Falicov-Kimball model, like the Ising model, must either be degenerate or spontaneously break its global particle-hole symmetry, which it does at every $U\neq0$. The Kitaev models provide realizations of the second scenario: the anomalous fermionic $(d-1)$-form symmetry of the spin model has its anomaly lifted when embedded in the Hubbard model. 
In particular, the emergent anomaly of the one-form symmetry in the 2D Kitaev parent leads to the interpretation of the orthogonal Majorana semimetal phase obtained in the Mott limit as an intrinsically gapless SPT, as described in Ref.~\cite{anomalybandits2026-igspt-orthogonal-metal}. As a consequence, the physical fermions become gapless at the boundary, even though they are gapped in the bulk, which we confirmed explicitly through the algebraic decay of the edge correlations of the physical Majoranas.

Along the way, we showed that retaining the exact one-form symmetry of the Kitaev models in their parent Hubbard models comes at a price. Comparing with previously proposed Kitaev-Hubbard models, we proved that within the family of Hubbard models with two-body hopping and pairing terms, one cannot have both: one must give up either the exact one-form symmetry, and with it the tractability of the model, or charge conservation. 

Our results present several avenues for further study. An appealing aspect of the models captured by our framework is that, despite their tractability, they only involve two-body nearest-neighbor interactions. We therefore expect our framework to be relevant for generating models with experimental relevance, both in solid-state systems and quantum simulator platforms.
From a theoretical perspective, it would be interesting to explore the classes of generalized symmetries that can be incorporated into our construction. Going beyond higher symmetries, one may consider \emph{non-invertible} symmetries ~\cite{shao2023-tasi-noninvertible,seiberg2024-majorana-ising}, which lack a group-like structure. Many examples of spin models with noninvertible symmetries are known (e.g., see Refs.~\onlinecite{seifnashri-2024-cluster,fechisin-2025-cluster,gorantla-2025-tensor,chung-2026-qudit,Kourkoulou2026Onsager} for a non-exhaustive list). It would be interesting to see whether our framework could be employed to embed these or related models into fermionic models realizing the noninvertible symmetry exactly \cite{inamura-2023,chatterjee-2024}. Other interesting generalized symmetries to explore in this context are continuous-yet-non-compact symmetries which have recently been found in local lattice models (See e.g.~Refs.~\onlinecite{Chatterjee2025,GioiaThorngren2026,Kim2026,LewSmith2026CPT}). Though a less exotic direction, it would be useful to find a variant of our model that preserves the $U(1)$ symmetry yet remains tractable. By the result above, this requires going beyond the family considered here, for example to multi-orbital models or multi-body interactions, as in the companion work of Ref.~\cite{anomalybandits2026-igspt-orthogonal-metal}. Such a model may be of greater relevance to experiment and would also provide a realization of a genuine orthogonal metal (in the sense of having a $U(1)$ symmetry), providing a tractable platform for the study of non-Fermi liquid physics. 

The applications of our work to Kitaev models suggests several additional directions to explore. For instance, while the ground state of the Kitaev honeycomb model is exactly solvable, the \emph{dynamics} of the model are more challenging and has led to a rich study with interesting exact results \cite{baskaran-2007-kitaev-dynamics,knolle-2014-dynamics-spin-liquid,knolle-2015-dynamics-fractionalization,knolle2016dynamics}. A natural question is whether the tractability of the Kitaev parent Hubbard models could provide a handle on studying their dynamics. Separately, generalizations of the Kitaev model supporting $\mathbb{Z}_N$ parafermions have been proposed in, e.g., Refs.~\onlinecite{barkeshli2015-generalized-kitaev,fendley2012-parafermion}. Their Hubbard-type parents could potentially be tractable as well, through a mapping to the Potts model coupled to parafermions, since the Potts model can be efficiently simulated with QMC. It may be interesting to develop variants of our model which remain tractable 
and realize these more exotic models in the Mott limit. 
We leave these explorations to future work.

\acknowledgments

RV thanks Ryan Thorngren and Ashvin Vishwanath for collaboration on an upcoming companion work \cite{anomalybandits2026-igspt-orthogonal-metal}. YCC acknowledges support from the UChicago--Taiwan Student Exchange (UCTS) Fellowship, a summer research program in the sciences between the University of Chicago and universities in Taiwan. RS and RV acknowledge support from the DARPA MeasQuIT program under agreement no.~HR00112490361.

\textit{AI Disclosure.} While the higher-form-symmetric Hubbard parent of the Kitaev model was conceived and analyzed by humans, its generalization to arbitrary spin models was developed interactively with Anthropic's Claude and OpenAI's ChatGPT. These LLM's also assisted with (i) code generation for QMC, (ii) writing Appendix \ref{app:decomp} and \ref{app:solving_lambda}, and (iii) identifying the connections to the FK and Chen-Li-Ng models described in Sec.~\ref{sec:Ising Model} and Table~\ref{tab:family}.
Figures were generated using AI, but all text in this paper was human written, with limited use of AI tools to check grammar and improve flow. All AI output was verified independently by the authors.

\bibliography{references}

\appendix

\section{Decomposing a spinful fermion into a spinless fermion and spin operator \label{app:decomp}}

In the main text, we described how a spinful fermion can be written in terms of a Majorana operator $c$, which is a singlet under $\bm L = \bm S + \bm \eta$, and an $\bm L$-triplet, $b^\alpha = L^\alpha b$, where $b$ is another Majorana. That a spinful fermion can be expressed as a composite of $\bm L$ and a spinless fermion, which is equivalent to the previous description, was shown in Refs.~\cite{ChandlerGunn1997,OstlundGranath2006,Kumar2008}. Here, we show how this decomposition follows purely from symmetry considerations alone. We first note that a
spinful complex fermion can always be written in terms of four Majorana fermions, which transform into one another under $SO(4)$ rotations. We note that $(SU(2) \times SU(2))/\mathbb Z_2 \cong SO(4)$ and we define $\bm S$ and $\bm \eta$ to be the generators of the two $SU(2)$ factors, respectively.
The rotations generated by $\bm L = \bm S + \bm \eta$ 
form the diagonal subgroup, and since $\frac{1}{2} \otimes \frac{1}{2} = 0 \oplus 1$, they leave one direction invariant and rotate the other three as a vector. An orthogonal change of basis adapted to 
this split (which preserves the Majorana algebra) thus gives a singlet $c$ and a triplet $b^\alpha$, labelled such that $b^\alpha$ rotates like $L^\alpha$, under the rotations generated by $\bm L$. These are four mutually anticommuting Majorana operators, all linear in the original fermion operators.

While these \emph{operators} decompose as $0 \oplus 1$, the four \emph{states} form two $\bm L$-doublets,  
i.e., $\bm L$ acts as a spin-$\frac{1}{2}$ on all four states (for the choice of $\bm S$ and $\bm \eta$ as the spin and pseudospin, respectively, these doublets are $\{|{\uparrow}\rangle, |{\downarrow}\rangle\}$ and $\{|0\rangle, |{\uparrow\downarrow}\rangle\}$). 
Schur's lemma then implies that the only vector operator is $\bm L$ itself times an operator commuting with $\bm L$. Hence $b^\alpha = L^\alpha b$ for some $b$ with $[\bm L,b]=0$. In particular, $[L^\alpha,b^\alpha] = [L^\alpha, L^\alpha b] = L^\alpha [L^\alpha,b] = 0$ (no sum), such that $b= L^\alpha b^\alpha$ is independent of $\alpha \in \{x,y,z\}$ and is Hermitian, with $b^2 = (L^\alpha)^2 (b^\alpha)^2 = 1$. Moreover, $0 = \{c,b^\alpha\} = L^\alpha \{c,b\}$ gives $\{c,b\}=0$, so $b$ is a Majorana operator anticommuting with $c$. Finally, $b^x b^y b^z = L^x L^y L^z\, b^3 = i b$, i.e., $b = -i b^x b^y b^z$, and the fermion parity is $D = c\, b^x b^y b^z = i c b$. 

In conclusion, we have decomposed a single spinful complex fermion in terms of two Majorana operators $c$ and $b$ [together giving one spinless complex fermion, $f = \frac{1}{2}(c+ib)$] and a spin operator $\bm L$ that commutes with both. Moreover, after fixing 
the representation of $\bm L$ in terms of the
fermion operator (here $\bm L = \bm S + \bm \eta$, with $\bm S$ and $\bm \eta$ chosen to be the spin and psuedo spin operators), $c$ and $b$ are uniquely fixed (up to signs), since the singlet and triplet each appear only once. 

Let us restrict to bipartite lattices. 
Explicitly, on $A$ sites, $L^z = 2n_\uparrow - 1$ and $L^- \equiv \frac{1}{2}(L^x - iL^y) = (d_\downarrow + d_\downarrow^\dagger)\, d_\uparrow$, so the only Majorana linear in $d_\sigma$ that commutes with $\bm L$ is $c = i(d_\downarrow^\dagger - d_\downarrow)$. The triplet lies in the span of the three Majoranas anticommuting with $c$, namely $d_\downarrow + d_\downarrow^\dagger$ and the two of $d_\uparrow$; its $z$-component must commute with $L^z$, which singles out $b^z = -(d_\downarrow + d_\downarrow^\dagger)$, with the sign fixed by $D = ibc$. Hence $b = L^z b^z = (-1)^{n_\uparrow}(d_\downarrow + d_\downarrow^\dagger)$, and the other two components follow from $b^\alpha = L^\alpha b$: $\frac{1}{2}(b^x - i b^y) = L^- b = d_\uparrow$, i.e., $b^x = d_\uparrow + d_\uparrow^\dagger$ and $b^y = i(d_\uparrow - d_\uparrow^\dagger)$. Conversely, $d_\uparrow = L^- b$ and $d_\downarrow = \frac{1}{2}(ic - L^z b)$. On $B$ sites, the same holds with $d_\sigma \to i d_\sigma$. This reproduces the factorization of Refs.~\cite{ChandlerGunn1997,OstlundGranath2006,Kumar2008} and leads us to Eq.~\eqref{eq:d_majorana} in the main text. 

\section{Solving for $t$ and $\lambda$}
\label{app:solving_lambda}

Here we show that for any real $3\times3$ matrix $J$, Eq.~\eqref{eq:Jlambda},
\begin{equation}
  \frac{U}{2}J = t\lambda + \operatorname{cof}\lambda ,
  \label{eq:app_Jlambda}
\end{equation}
has an exact solution $(t,\lambda)$. The key is that $t$ is a free parameter: by choosing $t$ large enough, $t^2 \gg U\|J\|$, we can solve Eq.~\eqref{eq:app_Jlambda} iteratively and use the Banach fixed-point theorem to guarantee that the iteration converges to an exact solution.

\textit{Iteration.--}Equation~\eqref{eq:app_Jlambda} can be rewritten as a fixed-point equation $\lambda = F(\lambda)$, with
\begin{equation}
\lambda_{n+1} = F(\lambda_n) \equiv \frac{1}{t}\left(\frac{U}{2}J - \operatorname{cof}\lambda_n\right), \qquad \lambda_0 = 0 .
\label{eq:lambda_iteration}
\end{equation}
For large $t$, the first iterate is $\lambda_1 = UJ/(2t)$, and since $\operatorname{cof}\lambda$ is quadratic in $\lambda$, each further step changes $\lambda$ by a relative amount of order $U\|J\|/t^2$:
\begin{equation}
\lambda = \frac{U}{2t}J - \frac{U^2}{4t^3}\operatorname{cof}J + \mathcal{O}\!\left(\frac{U^3\|J\|^3}{t^5}\right).
\end{equation}
For rank-one $J$, as in the Ising and Kitaev models, $\operatorname{cof}J = 0$ and $\lambda = UJ/(2t)$ exactly.

\textit{Reduction to diagonal form.--}To make the convergence precise, we use that $\operatorname{cof}(AB) = \operatorname{cof}(A)\operatorname{cof}(B)$ for all $3\times3$ matrices and $\operatorname{cof}R = R$ for $R\in SO(3)$, so that $\operatorname{cof}(R_1\Lambda R_2^T) = R_1\operatorname{cof}(\Lambda)R_2^T$ for $R_{1,2}\in SO(3)$. Writing $J$ in its signed singular value decomposition, $J = R_1 D R_2^T$ with $R_{1,2}\in SO(3)$ and $D = \operatorname{diag}(J_1,J_2,J_3)$, the iteration preserves the form $\lambda_n = R_1\Lambda_n R_2^T$ with $\Lambda_n = \operatorname{diag}(l_1,l_2,l_3)$. Since $\operatorname{cof}\Lambda = \operatorname{diag}(l_2l_3,\,l_3l_1,\,l_1l_2)$, Eq.~\eqref{eq:app_Jlambda} reduces to
\begin{equation}
  t\,l_\alpha + l_\beta l_\gamma = d_\alpha, \qquad d_\alpha \equiv \frac{U}{2}J_\alpha,
  \label{eq:app_scalar}
\end{equation}
with $(\alpha,\beta,\gamma)$ cyclic, and the iteration becomes $l_\alpha \mapsto F_\alpha(l) = (d_\alpha - l_\beta l_\gamma)/t$.

\textit{Convergence.--}Let $d = \max_\alpha|d_\alpha|$ and consider the cube $B_r = \{l : \max_\alpha|l_\alpha|\le r\}$ with $r = 2d/t$. If $t^2 > 4d$, then $F$ maps $B_r$ into itself, since $|F_\alpha(l)| \le (d+r^2)/t \le r$. Moreover, $F$ is a contraction on $B_r$, i.e., it brings any two points closer by a fixed factor $q<1$: since $l_\beta l_\gamma - l'_\beta l'_\gamma = l_\beta(l_\gamma - l'_\gamma) + (l_\beta - l'_\beta)l'_\gamma$, we have $\max_\alpha|F_\alpha(l) - F_\alpha(l')| \le q\max_\alpha|l_\alpha - l'_\alpha|$ with $q = 2r/t = 4d/t^2 < 1$. By the Banach fixed-point theorem~\cite{banach1922}, Eq.~\eqref{eq:app_scalar} then has a unique solution in $B_r$, and the iteration~\eqref{eq:lambda_iteration} converges to it, with the error decreasing as $q^n$. The solution is exact, not an approximation; the iteration is merely a way to construct it.

In summary, for any $J$ and any
\begin{equation}
  t > \sqrt{2U\max_\alpha|J_\alpha|},
  \label{eq:t_lb}
\end{equation}
Eq.~\eqref{eq:Jlambda} has an exact solution $\lambda = R_1\Lambda R_2^T$, unique among solutions with $\max_\alpha|l_\alpha|\le U\max_\alpha|J_\alpha|/t$. Equivalently, for fixed $t$ and $U$, any spin model can be realized after rescaling $J$ by an overall factor, which changes the spin model only by its energy scale. This condition \eqref{eq:t_lb} guarantees a solution, but is not necessary. For example, the Heisenberg parent is constructed with $\lambda = t\,\openone$.

\section{Numerical Method} \label{app:numerics}

To extract the phase diagram of the TFIM, we employed the Stochastic Series Expansion (SSE) quantum Monte Carlo algorithm~\cite{sandvik1999-operator-loop-update,sandvik2003-sse-arbitrary-interactions,sandvik2019-sse-methods-review} on a honeycomb lattice with periodic boundary conditions (a torus). We simulated systems of linear size $L=6$ and $L=10$ unit cells ($2\times6\times6=72$ and $2\times10\times10=200$ sites). The inverse temperature was scaled with the linear system size as $\beta=2L$, giving $\beta=12$ and $\beta=20$ respectively. The transition has dynamical exponent $z=1$, so fixing the ratio $\beta/L$ keeps the space-time aspect ratio of the effective $(2+1)$-dimensional system constant. As a result, finite-size corrections, and hence the scaling collapse, depend on $L$ alone. Each simulation used 400 updates for thermalization, followed by 2000 updates for statistical averaging.

The phase diagram is symmetric under permutations of $(t_x,t_y,t_z)$, which act as rotations and reflections of the triangle $t_x+t_y+t_z=3$. We therefore only need to determine the phase boundary on the irreducible wedge $t_x\ge t_y\ge t_z$, covering $1/6$ of the triangle, and obtain the rest by symmetry. Within this wedge we sampled 42 coupling points on ten rows $t_x=1.00,1.22,\dots,2.98$. In each row $t_y$ ranges from $(3-t_x)/2$ to $\min(t_x,\,3-t_x-0.01)$, and $t_z=3-t_x-t_y$. These points span the isotropic point $(1,1,1)$ to the corner $(2.98,0.01,0.01)$. For each coupling point we scanned the Hubbard interaction over 25 equally spaced values $U\in[0.2,\,10]$, which corresponds to transverse fields $U/4\in[0.05,\,2.5]$ in $H_{\rm Ising}$. In total this amounts to $42\times25\times2=2100$ independent simulations.

\begin{figure}
    \centering
    \includegraphics[width=1\linewidth]{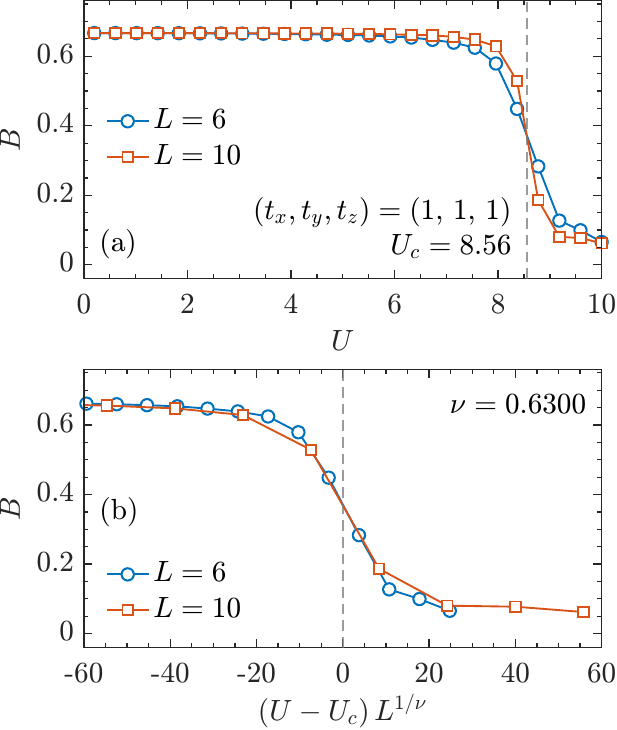}
    \caption{Top figure: Binder ratio as a function of $U$. Bottom image: Binder ratio curves for different system sizes collapse onto the same curve near the critical point.}
    \label{fig:scalingCollapse2}
\end{figure}

To extract the phase boundary of the spin sector, we used the Binder ratio
\begin{equation}
    B = 1-\frac{\langle m^4\rangle}{3\langle m^2\rangle^2},
    \qquad m=\frac{1}{N}\sum_{n}\sigma^z_n,
    \label{eq:binder}
\end{equation}
where $N$ is the number of sites. Deep in the ordered phase $B\to 2/3$, and in the disordered phase $B\to 0$. At a continuous transition $B$ is scale invariant, so the curves $B(U)$ for different $L$ cross at the critical point $U_c$. Near the transition, $B$ obeys the finite-size scaling form
\begin{equation}
    B(U,L) = f\!\left[(U-U_c)\,L^{1/\nu}\right].
    \label{eq:collapse}
\end{equation}
The $2$D quantum TFIM lies in the universality class of the $3$D classical Ising model, so the correlation-length exponent is known, $\nu = 0.629971(4)$~\cite{kos2016-precision-islands}. With $\nu$ fixed, $U_c$ is the only free parameter. For each $(t_x,t_y,t_z)$ we determined it as the value that best collapses the data from both system sizes onto a single curve \ref{fig:scalingCollapse2}.

\subsection{Perturbative phase boundaries near the corners and edges of the triangle}

Near the edges of the phase triangle ($t_\alpha \approx 0$ for one $\alpha$) and
near its corners (two $t_\alpha \approx 0$), sampling the corresponding Ising bond
terms in SSE becomes inefficient, since those operators are rarely inserted.
In these regions, however, the small couplings let us locate the phase boundary
of $H_{\rm Ising}$ (Eq.~\eqref{eq:HIsing}) perturbatively.

\emph{Near a corner.} Take $t_x = t_y \equiv t_s \ll t_z$. At zeroth order, each
$z$-bond is an isolated antiferromagnetic dimer $t_z\sigma^z_m\sigma^z_n$ with two
degenerate ground states $|{\uparrow\downarrow}\rangle$ and $|{\downarrow\uparrow}\rangle$,
separated by a gap $2t_z$ from $|{\uparrow\uparrow}\rangle$ and $|{\downarrow\downarrow}\rangle$.
We treat each dimer as an effective spin $\tau$, with
$\tau^z \equiv \sigma^z_m = -\sigma^z_n$. Contracting every $z$-bond of the honeycomb
lattice to a point gives a square lattice of effective spins. The $t_x$ and $t_y$
bonds are diagonal in the $\sigma^z$ basis, so to first order they become
nearest-neighbor Ising couplings of strength $t_s$. Their signs can be removed by
flipping $\tau$ on one sublattice of the square lattice. The transverse field $U/4$
takes a dimer out of the low-energy subspace, so its first-order contribution
vanishes. At second order, the two processes in which the two spins of a dimer are
flipped one after the other (each passing through an intermediate state of energy
$2t_z$) produce an effective transverse field. Using projector/Green's-function
perturbation theory, we obtain, up to a constant,
\begin{equation}
  H_{\rm eff} = t_s \sum_{\langle p,q\rangle \in \square} \tau^z_p \tau^z_q
  + \frac{(U/4)^2}{t_z} \sum_{p} \tau^x_p
  + \mathcal{O}\!\left(\frac{U^2 t_s}{t_z^2},\ \frac{U^4}{t_z^3}\right),
  \label{eq:Heff_square}
\end{equation}
which is the TFIM on the square lattice. Its critical point is known from QMC:
$(h/J)_c = 3.044$~\cite{blote2002-transverse-ising}. The phase boundary near the corner is therefore
\begin{equation}
  \frac{U_c^2}{16\, t_z t_s} = 3.044,
  \qquad \text{i.e.}\qquad
  U_c = 4\sqrt{3.044\, t_s (3 - 2t_s)},
  \label{eq:Uc_corner}
\end{equation}
where we used $t_x + t_y + t_z = 3$. At the transition, $U/4 \sim \sqrt{t_s t_z}$, which is parametrically larger than $t_s$ but smaller than $t_z$ as $t_s\to0$, so the perturbation theory is self-consistent.

\emph{Near an edge.} When $t_z \to 0$, the honeycomb lattice decouples into zigzag
chains with alternating bonds $t_x$ and $t_y$ in a transverse field $U/4$.
A Jordan-Wigner transformation maps each chain to a Kitaev (Majorana) chain with
staggered couplings $t_x$, $t_y$ and on-site chemical potential $U/4$. The chain
is critical when the product of the bond couplings equals the product of the
on-site terms over one unit cell:
\begin{equation}
  t_x t_y = \frac{U_c^2}{16}.
  \label{eq:Uc_edge}
\end{equation}
For small but finite $t_z$, the chains are coupled and the system becomes
two-dimensional. Equation~\eqref{eq:Uc_edge} is then the $t_z \to 0$ limit of the
boundary, and the leading corrections come from the interchain coupling $t_z$. By combining phase boundary points sampled with QMC and analytical curves near the tips and edges of the phase triangle, we can interpolate the entire phase boundary.

\end{document}